\documentclass[11pt]{article}
\usepackage{amsmath,amssymb,amsfonts,amsthm,latexsym}
\usepackage{graphicx,booktabs,multirow}
\usepackage{enumerate,setspace,geometry,changepage,lipsum,xr}
\usepackage[toc,title,titletoc,header]{appendix}
\usepackage{titletoc}
\usepackage{etoc}
\usepackage[bottom]{footmisc}
\usepackage[authoryear]{natbib}
\usepackage{xstring} 

\numberwithin{equation}{section}

\usepackage[pdfborder={0 0 0},colorlinks=true,linkcolor=magenta,citecolor=black,filecolor=magenta]{hyperref}
\newcommand{\myref}[2]{\hyperref[#1]{#2}}

\usepackage{lineno,etoolbox}
\setpagewiselinenumbers

\allowdisplaybreaks

\def\qed{\rule{2mm}{2mm}}

\newtheorem{theorem}{Theorem}
\newtheorem{lemma}{Lemma}
\newtheorem{corollary}{Corollary}
\newtheorem{assumption}{Assumption}

\newtheorem{proposition}{Proposition}

\theoremstyle{definition}
\newtheorem{example}{Example}
\newtheorem{remark}{Remark}
\theoremstyle{plain}

\newcounter{assumptionM}
\newcounter{assumptionA}
\def\theassumptionM{M.\arabic{assumptionM}}
\def\theassumptionA{A.\arabic{assumptionA}}
\AtEndEnvironment{remark}{~\qed}%
\AtEndEnvironment{example}{~\qed}%

\newcommand{\R}{\mathbf{R}}
\newcommand{\A}{\mathbf{A}}
\newcommand{\ind}{I}
\newcommand{\Q}{\mathbf{Q}}
\newcommand{\C}{\mathcal{C}}

\newtheorem{algorithm}{Algorithm}
\newcommand{\excontref}{}
\theoremstyle{definition}
\newtheorem*{examplecontinner}{Example~\excontref\ (continued)}
\theoremstyle{plain}
\newenvironment{examplecont}[1]{\renewcommand{\excontref}{\ref{#1}}\begin{examplecontinner}}{~\qed\end{examplecontinner}}

\begin{document}
\author{
Federico A. Bugni \\
Department of Economics\\
Northwestern University \\
\url{federico.bugni@northwestern.edu}
\and
Ivan A.\ Canay \\
Department of Economics\\
Northwestern University\\
\url{iacanay@northwestern.edu}
\and
Deborah Kim \\
Department of Economics\\
University of Warwick\\
\url{deborah.kim@warwick.ac.uk}
}

\title{Permutation Tests for Compatibility\thanks{The ideas and the main arguments of the proofs are our own. We used Claude Fable, GPT Astra, and Refine.ink to help produce R code, revise the exposition of the draft, and check the formal arguments. We take responsibility for the manuscript and for any errors.}}

\maketitle

\vspace{-1cm}
\begin{spacing}{1.1}
\begin{abstract}
  This paper establishes the finite-sample validity of the standard permutation test for a general class of problems in which the null hypothesis need not imply the randomization hypothesis on which the usual justification rests.  We consider a setting in which a researcher observes two independent random samples from possibly different distributions and wishes to test whether these distributions are compatible with a given restriction. By compatibility, we mean that there exists a joint distribution with the two distributions as marginals under which the restriction holds with probability one.  We refer to this null hypothesis as a \emph{compatibility hypothesis}.  Under a suitable condition on the test statistic, we show that the standard permutation test controls size in finite samples. We also exploit a connection to the optimal transport literature to provide a general construction of test statistics that satisfy this restriction. We illustrate the usefulness of our framework by showing how several hypothesis testing problems of interest in economics can be formulated as compatibility hypotheses. These include testing for stochastic dominance, testing instrument validity, and testing restrictions implied by models of entry games. Finally, we illustrate a three-step template for empirical practice in Connecticut's Jobs First experiment. We use it to construct a joint test of the 16 inequalities that the revealed preference model of \citet{kline/tartari:16} implies for the distributions of earnings and welfare receipt under the two policies.
\end{abstract}
\end{spacing}

\noindent KEYWORDS: permutation tests, stochastic dominance, instrument validity, optimal transport.

\noindent JEL classification codes: C12, C14.

\thispagestyle{empty}

\newpage

\section{Introduction}\label{sec:intro}

This paper establishes the finite-sample validity of the standard permutation test for a general class of problems in which the null hypothesis need not imply the randomization hypothesis on which its usual justification rests. A researcher observes two independent random samples from possibly different distributions and wishes to test whether these distributions are compatible with a given restriction, in the sense that there exists a joint distribution with the two distributions as marginals under which the restriction holds with probability one. We refer to this null hypothesis as a \emph{compatibility hypothesis}. Under the randomization hypothesis, the pooled observations are exchangeable, and the permutation test controls size for any test statistic \citep[Chapter~15]{lehmann/romano:05}. A compatibility hypothesis allows the two distributions to differ, so this argument does not apply. We show that the permutation test nevertheless controls size in finite samples under suitable conditions on the test statistic. Importantly, unlike under the randomization hypothesis, the choice of test statistic matters for validity and not only for power. We also use a connection with optimal transport to construct statistics that satisfy these conditions. Our applications include testing for stochastic dominance, testing instrument validity, testing the revealed preference restrictions of \citet{kline/tartari:16} in Connecticut's Jobs First experiment, and testing restrictions implied by models of entry games.

To illustrate the problem, consider testing whether the distribution of $Y$ first-order stochastically dominates that of $X$. A large literature develops tests of this hypothesis based on asymptotic approximations \citep[see, e.g.,][]{mcfadden:1989,barrett/donald:2003,linton/song/whang:2010}. A natural alternative is to compare the one-sided Kolmogorov--Smirnov (KS) statistic with its permutation distribution. When both distributions are continuous, equality is the least favorable, so the classical argument applies \citep{bugni/canay/kim:25}. In the presence of ties, however, increasing an observation in the $Y$ sample can turn a nonrejection into a rejection, even though it cannot increase the KS statistic (Example~\ref{ex:ties}). Our main result implies that the permutation KS test nevertheless controls size in finite samples for every pair of distributions satisfying dominance and every pair of sample sizes, with or without ties.

Our approach starts from an equivalent formulation of dominance: the distribution of $Y$ dominates that of $X$ if and only if there is a joint distribution with these marginals under which $Y\ge X$ with probability one. More generally, given a correspondence $\Gamma$ that specifies which values of $Y$ are compatible with each value of $X$, we say that the distributions $P_X$ and $P_Y$ of $X$ and $Y$ are compatible if some joint distribution with these marginals puts probability one on compatible pairs of $X$ and $Y$. Such pairs are never observed, and the independence of the two samples places no restriction on the joint distribution, which serves only to express a restriction on the marginals. Several seemingly unrelated hypotheses share this structure. In the case of instrument validity, we pair a unit's treatment and outcome under one value of the instrument with its treatment and outcome under the other. In Connecticut's Jobs First experiment, we pair a woman's earnings and welfare receipt under the two policies. In entry games, we pair an observed entry profile with the set of equilibrium profiles associated with a realization of the profit shocks.

Theorem~\ref{thm:main} shows that the permutation test controls size in finite samples, uniformly over the null hypothesis, for every pair of sample sizes and with or without ties, provided the test statistic is computed by the same rule for every assignment (Assumption~\ref{ass:invariance}) and satisfies a comparison condition (Assumption~\ref{ass:comparison}). Our result is also interesting in light of the role that studentization plays in establishing the asymptotic validity of permutation tests when the randomization hypothesis fails (\citealp[see, e.g.,][]{chung/romano:13}; \citealp[Section~4.3]{bugni/canay/shaikh:18}). In our setting, studentization can instead be counterproductive. As we illustrate in Remark~\ref{rem:studentize}, a standardized Cram\'er--von Mises statistic violates the comparison condition, and the resulting test overrejects at a distribution satisfying dominance.

The key insight behind Theorem~\ref{thm:main} is that, under the null hypothesis, we can generate the two independent samples through an artificial randomized experiment in which each compatible pair is randomly assigned to reveal either its first or its second component. The advantage of this representation is that it allows us to use arguments from the literature on randomization tests for bounded null hypotheses in finite populations \citep{caughey/etal:2023}. Holding the pairs fixed, our comparison condition ensures that the permutation test rejects only when an infeasible randomization test that uses both components of each pair rejects. The validity of the infeasible test follows from the usual argument for randomized experiments. Our contribution is to show how the compatibility hypothesis allows us to bring these arguments to bear on a two-sample problem in which there is no random assignment.

An important question is how to construct test statistics that satisfy our conditions. In some applications, including stochastic dominance and instrument validity, natural test statistics already satisfy them. More generally, we exploit a connection with optimal transport \citep{villani:03} to construct such statistics systematically. The compatibility hypothesis implies the inequalities $P_X(C)\le P_Y(\Gamma(C))$, where $C$ is a Borel set of values of $X$ and $\Gamma(C)$, the set of values of $Y$ compatible with at least one point in $C$, is also Borel. Under suitable conditions, these inequalities characterize the null hypothesis \citep{strassen:65,ekeland/galichon/henry:10}. We show how to construct a permutation test based on the largest violation of the sample analogs of any collection of these inequalities chosen in advance. Under a mild measurability condition, the resulting test controls size in finite samples (Corollary~\ref{cor:rows}). The choice of inequalities can, however, affect power. In Section~\ref{sec:power}, we provide finite-sample lower bounds on the power of the resulting test against alternatives that violate the chosen inequalities by a given amount.

Section~\ref{sec:iv} revisits the test of instrument validity of \citet{kitagawa:15} in the local average treatment effect model of \citet{imbens/angrist:94}. Instrument validity is equivalent to a compatibility hypothesis for the treatment--outcome pairs in the two instrument groups, whose distributions differ whenever the first stage is positive. We keep Kitagawa's test statistic and replace his bootstrap critical value with a permutation one. The construction in Section~\ref{sec:transport} in fact recovers Kitagawa's unweighted statistic. The resulting test controls size for every pair of group sizes and every nominal level, with or without ties, whereas the bootstrap test controls size asymptotically under conditions on the distributions and on the fraction of observations with each value of the instrument. 

Section~\ref{sec:application} studies Connecticut's Jobs First experiment. Jobs First pays the full welfare grant when reported earnings are at or below the poverty line and nothing above it, so a woman earning slightly above the line may gain by reducing her earnings and taking up welfare. \citet{kline/tartari:16} use the experiment to bound the fractions of women who respond along this and other margins of labor supply and welfare participation. Their bounds rest on a revealed preference model that implies 16 inequalities on the distributions of earnings and welfare receipt under the two policies. As they show, these inequalities exhaust the restrictions that their model places on the two distributions. We show that these restrictions form a compatibility hypothesis and construct a joint test of the 16 inequalities with finite-sample size control. We are awaiting access to the microdata and will report the results in a subsequent version of the paper.

The connection with optimal transport may also be useful in settings beyond those considered in the main text. In particular, it allows us to extend our analysis to problems in which the two samples take values in different spaces. We also show that the permutation test controls size under the weaker null hypothesis that the value of the associated optimal transport problem is zero, which can hold even when no compatible joint distribution exists. Since these extensions require additional notation, we develop them in Appendix~\ref{app:spaces}. We illustrate the first extension in the context of entry games with multiple equilibria \citep{tamer:03,ciliberto/tamer:10}. There, the second sample consists of the sets of equilibrium entry profiles in simulated markets, and compatibility at a candidate value of the parameters requires that the observed distribution of entry decisions be rationalizable by some selection among the equilibria of the game \citep{galichon/henry:11}. Our approach delivers confidence sets with finite-sample coverage without specifying how firms select among equilibria. We also discuss the relationship between our approach and that of \citet{li/henry:26}, who develop finite-sample inference in incomplete models.

The remainder of the paper is organized as follows. Section~\ref{sec:problem} introduces the testing problem and describes the permutation test. Section~\ref{sec:validity} establishes its finite-sample validity. Section~\ref{sec:transport} provides a general construction of test statistics satisfying our conditions. Sections~\ref{sec:iv} and~\ref{sec:application} present the applications, and Section~\ref{sec:power} studies power. The proofs of the main results are collected in Appendix~\ref{app:proofs}. Additional results and proofs are provided in the supplemental appendix.

\section{The Testing Problem}\label{sec:problem}

\subsection{Compatibility}\label{sec:compatibility}

We observe two independent samples, $X_1,\dots,X_{n_x}$ i.i.d.\ with distribution $P_X$ and $Y_1,\dots,Y_{n_y}$ i.i.d.\ with distribution $P_Y$, where the sample sizes $n_x,n_y\ge1$ are arbitrary. Both $P_X$ and $P_Y$ are unknown and arbitrary Borel probability measures on $\R^k$.\footnote{For simplicity, we take both samples to belong to the same Euclidean space. Appendix~\ref{app:spaces} allows the two samples to take values in different Polish spaces and illustrates this extension with an entry game.} We denote by $P$ the joint distribution of $\{X_i:i\ge1\}$ and $\{Y_j:j\ge1\}$, the two independent i.i.d.\ sequences whose first $n_x$ and $n_y$ terms we observe, so that $P$ does not depend on the sample sizes. We denote by $\mathbf P$ the set of all such distributions and write $P\{\cdot\}$ and $E_P[\,\cdot\,]$ for probabilities and expectations under $P$.

Our hypothesis testing problem concerns the two marginal distributions $P_X$ and $P_Y$. Let $\Gamma$ be a known correspondence that assigns to each $x\in\R^k$ a set $\Gamma(x)\subseteq\R^k$, and assume that its graph $\{(x,y)\in\R^k\times\R^k:y\in\Gamma(x)\}$ is a Borel set. We say that a pair $(x,y)\in\R^k\times\R^k$ is \emph{compatible} if $y\in\Gamma(x)$. Let $\Q(P_X,P_Y)$ denote the set of distributions $Q$ of a pair $(X,Y)$ on $\R^k\times\R^k$ with marginal distributions $P_X$ and $P_Y$. We say that $P_X$ and $P_Y$ are \emph{compatible} if there exists a $Q\in\Q(P_X,P_Y)$ under which $(X,Y)$ is compatible almost surely, i.e., $Q\{Y\in\Gamma(X)\}=1$. Our goal is to test the hypotheses
\begin{equation}\label{eq:H0}
H_0:P\in\mathbf P_0\qquad\text{versus}\qquad H_1:P\in\mathbf P\setminus\mathbf P_0~,
\end{equation}
where
\begin{equation}\label{eq:P0}
\mathbf P_0:=\big\{P\in\mathbf P:Q\{Y\in\Gamma(X)\}=1\text{ for some }Q\in\Q(P_X,P_Y)\big\}~.
\end{equation}
We call $H_0$ in \eqref{eq:H0} a \emph{compatibility hypothesis}.

This null hypothesis may seem abstract, and the role of $Q$ in \eqref{eq:P0} deserves some attention. We never observe pairs of $(X,Y)$: each observation belongs to one of the two samples, and the samples are mutually independent. The distribution $Q$ only serves to express a restriction on $P_X$ and $P_Y$, so independence of the samples places no restriction on $Q$, and the null hypothesis holds as soon as one such $Q$ exists. In particular, the procedure we study does not match observations across samples, check whether any particular pair is compatible, or estimate $Q$.

Our running example is stochastic dominance, which we introduce in Example~\ref{ex:sd} below. The same null hypothesis also covers the other applications mentioned in the introduction: instrument validity, which we study in Section~\ref{sec:iv}; the revealed preference restrictions in Connecticut's Jobs First experiment, which we use in the empirical application of Section~\ref{sec:application}; and entry games, which we discuss in Appendix~\ref{app:spaces}.

\begin{example}[Stochastic dominance]\label{ex:sd}
A distribution $P_Y$ on $\R$ first-order stochastically dominates a distribution $P_X$ on $\R$ if their respective c.d.f.s $F_Y$ and $F_X$ satisfy
\begin{equation}\label{eq:sd}
F_Y(t)\le F_X(t)\quad\text{for all }t\in\R~.
\end{equation}
As we show next, the stochastic dominance relationship in \eqref{eq:sd} is equivalent to a compatibility hypothesis with $k=1$ and $\Gamma(x)=[x,\infty)$. That is, \eqref{eq:sd} holds if and only if there exists a joint distribution $Q\in\Q(P_X,P_Y)$ under which $Y\ge X$ almost surely.

To see this, first suppose that there exists a joint distribution $Q\in\Q(P_X,P_Y)$ under which $Y\ge X$ almost surely. For every $t\in\R$, $F_Y(t)=Q\{Y\le t\}=Q\{X\le Y\le t\}\le Q\{X\le t\}=F_X(t)$, which proves \eqref{eq:sd}. Conversely, suppose that \eqref{eq:sd} holds. For any c.d.f.\ $F$, define the quantile $F^{-1}(u)=\inf\{t\in\R:F(t)\ge u\}$ for $u\in(0,1)$. By \eqref{eq:sd}, $\{t:F_Y(t)\ge u\}\subseteq\{t:F_X(t)\ge u\}$, so taking infimum over $t\in\R$ gives $F_Y^{-1}(u)\ge F_X^{-1}(u)$ for every $u\in(0,1)$. Let $U\sim U(0,1)$ and set $X=F_X^{-1}(U)$ and $Y=F_Y^{-1}(U)$. Then $X$ and $Y$ have distributions $P_X$ and $P_Y$, respectively, and $Y\ge X$ almost surely. Their joint distribution therefore provides the required $Q$. This construction applies to arbitrary c.d.f.s, and we use it again in Section~\ref{sec:sd}.
\end{example}

Our goal is a test that controls size in \emph{finite samples}: for a given $\alpha\in(0,1)$, its rejection probability should be at most $\alpha$ for every $P\in\mathbf P_0$ and every pair of sample sizes $n_x,n_y\ge1$, with no restriction on how the two sizes compare. Since the null hypothesis only asks for the existence of a compatible $Q$, many hypotheses of interest imply it, and size control under \eqref{eq:H0} then delivers size control under any of them, even when the hypothesis restricts the two distributions further.

\subsection{The Permutation Test}\label{sec:test}

A permutation test compares a test statistic computed from the two samples with its permutation distribution. This distribution is obtained by pooling the observations from the two samples and recomputing the statistic for every possible allocation of the pooled observations into two groups of sizes $n_x$ and $n_y$. Throughout this procedure, observations with identical values retain their original values, without any random tie-breaking. 

To describe these splits, we need some notation. Let $n=n_x+n_y$ and collect the data in
\[
W=(X_1,\dots,X_{n_x},Y_1,\dots,Y_{n_y})~,
\]
with $w=(w_1,\dots,w_n)$ denoting a realization of $W$. An \emph{assignment} is a vector $a=(a_1,\dots,a_n)$ in
\[
\A:=\Big\{a\in\{0,1\}^n:\sum_{i=1}^n a_i=n_y\Big\}~.
\]
Each assignment splits the entries of $w$ into two groups,
\begin{equation}\label{eq:groups}
X\text{ group}=(w_i)_{i:\,a_i=0}\qquad\text{and}\qquad Y\text{ group}=(w_i)_{i:\,a_i=1}~,
\end{equation}
of sizes $n_x$ and $n_y$. Each occurrence of a tied value counts as a separate observation.

We denote by $a_0$ the assignment whose first $n_x$ entries equal zero and whose remaining $n_y$ entries equal one. Under $a_0$, the $X$ and $Y$ groups formed from $W$ coincide with the original $X$ and $Y$ samples. Note that $a_0$ only reflects the order in which we wrote the data in $W$. The sampling experiment did not assign observations to groups at random, and $a_0$ should not be thought of as the realization of a random assignment.

Let $T(a,w)$ denote a test statistic computed from the two groups that $a$ forms from $w$, with large values providing evidence against $H_0$. Let $\mathbf G$ denote the set of permutations of $\{1,\dots,n\}$ and, for $\pi\in\mathbf G$, write $a^\pi=(a_{\pi(1)},\dots,a_{\pi(n)})$ and $w^\pi=(w_{\pi(1)},\dots,w_{\pi(n)})$. Throughout the paper, we impose the following {\em invariance} condition on the function $T$.

\begin{assumption}\label{ass:invariance}
The function $T$ is Borel measurable and satisfies $T(a^\pi,w^\pi)=T(a,w)$ for all $\pi\in\mathbf G$, $a\in\A$, and $w$.
\end{assumption}
In other words, the statistic depends only on which observations belong to each group, not on how the observations are numbered, so it is computed from the two groups by the same rule for every assignment.\footnote{Symmetry within each group would not suffice, since it allows the rule to change with the assignment; a statistic equal to the KS statistic at the observed assignment and to zero at every other assignment is symmetric within each group, yet the test rejects whenever the observed statistic is positive.}

For assignment $a\in\A$, let $\hat P_{X,a}$ and $\hat P_{Y,a}$ denote the empirical distributions of the $X$ and $Y$ groups formed by $a$.

\begin{examplecont}{ex:sd}
A positive difference between the empirical c.d.f.\ of the $Y$ sample and that of the $X$ sample at some point $t$ is evidence against \eqref{eq:sd}, so it is natural to reject when the largest such difference is large. Let
\[
\hat F_{X,a}(t)=\frac1{n_x}\sum_{i=1}^n(1-a_i)\,\ind\{w_i\le t\}
\qquad\text{and}\qquad
\hat F_{Y,a}(t)=\frac1{n_y}\sum_{i=1}^n a_i\,\ind\{w_i\le t\}
\]
denote the c.d.f.s of $\hat P_{X,a}$ and $\hat P_{Y,a}$. The one-sided Kolmogorov--Smirnov (KS) statistic is
\begin{equation}\label{eq:ks}
T(a,w)=\sup_{t\in\R}\big\{\hat F_{Y,a}(t)-\hat F_{X,a}(t)\big\}~,
\end{equation}
which satisfies Assumption~\ref{ass:invariance}. At $a=a_0$ and $w=W$, $\hat F_{X,a_0}$ and $\hat F_{Y,a_0}$ are the usual empirical c.d.f.s of the two samples, so $T(a_0,W)$ is the usual test statistic.
\end{examplecont}

Returning to a general statistic $T$ satisfying Assumption~\ref{ass:invariance}, define, for a reference assignment $a\in\A$, the permutation $p$-value
\begin{equation}\label{eq:pvalue}
p(a,w):=\frac1{|\A|}\sum_{\tilde a\in\A}\ind\{T(\tilde a,w)\ge T(a,w)\}~,
\end{equation}
where $|\A|=\binom{n}{n_y}$. The permutation test rejects $H_0$ when
\begin{equation}\label{eq:test}
p(a_0,W)\le\alpha~.
\end{equation}
By Assumption~\ref{ass:invariance}, averaging over all $n!$ permutations of the pooled observations gives the same $p$-value as \eqref{eq:pvalue}, since each assignment appears exactly $n_x!\,n_y!$ times, regardless of ties. 

When $|\A|$ is large, the $p$-value is computed from randomly drawn assignments. Algorithm~\ref{alg:pB} describes the version we recommend in practice.

\begin{algorithm}\label{alg:pB}
Fix the number of draws $B\ge1$.
\begin{enumerate}
\item Compute $T_0=T(a_0,w)$.
\item For $j=1,\dots,B$, choose $n_x$ of the $n$ positions uniformly at random, independently across $j$ and independently of the data, and let $A_j\in\A$ place these positions in the $X$ group and the remaining ones in the $Y$ group. Compute $T_j=T(A_j,w)$.
\item Compute
\[
p_B(a_0,w)=\frac1{B+1}\Big(1+\sum_{j=1}^B\ind\{T_j\ge T_0\}\Big)
\]
and reject $H_0$ if $p_B(a_0,w)\le\alpha$.
\end{enumerate}
\end{algorithm}

Each $A_j$ is uniformly distributed on $\A$, and the same assignment may be randomly drawn more than once. The one in the numerator of $p_B$ counts the observed statistic. 

Assumption~\ref{ass:invariance} is a property of the statistic, not of the data. The classical argument for permutation tests rests instead on a property of the distribution of the data: the distribution of the pooled vector $W$ is unchanged when its entries are permuted, which is known as the randomization hypothesis \citep[see e.g.][Definition~15.2.1]{lehmann/romano:05}. The null hypothesis in \eqref{eq:P0} does not imply this invariance. In Example~\ref{ex:sd}, equality $F_X=F_Y$ makes the pooled observations exchangeable, whereas the stochastic dominance in \eqref{eq:sd} alone does not. Under \eqref{eq:H0}, therefore, the usual justification for the permutation test does not apply.

\subsection{A Template for Empirical Practice}\label{sec:template}

We believe the test we present in this paper applies to a wide range of problems. Its implementation involves three steps.
\begin{enumerate}
\item Show that the null hypothesis of interest implies the compatibility hypothesis in \eqref{eq:P0}. This is the key step, and often the most difficult one to prove. We illustrate it in four applications throughout the paper.
\item Choose a test statistic that satisfies Assumption~\ref{ass:invariance}, and check that it satisfies Assumption~\ref{ass:comparison} in Section~\ref{sec:validity}. Section~\ref{sec:transport} gives a construction that automatically delivers a statistic satisfying both conditions. In many applications, however, the natural test statistic for the problem already satisfies both, as we illustrate for stochastic dominance and instrument validity.
\item Apply Algorithm~\ref{alg:pB} and reject the null hypothesis when $p_B\le\alpha$. This step follows the standard procedure for implementing a permutation test.
\end{enumerate}
In Section~\ref{sec:validity}, we establish that the resulting test controls size in finite samples. Readers interested primarily in applications can proceed directly to Section~\ref{sec:application}, where we illustrate these three steps in Connecticut's Jobs First experiment.

\section{Finite-Sample Validity}\label{sec:validity}

Establishing the finite-sample validity of the permutation test in our setting poses several challenges. As discussed in Section~\ref{sec:test}, the compatibility hypothesis does not imply the exchangeability of the pooled observations, ruling out the standard argument for the validity of permutation tests. Even in the seemingly simple case of stochastic dominance, two natural alternative strategies for establishing validity fail. The first is to exploit the monotonicity of the KS statistic. Increasing an observation in the $Y$ sample cannot increase the KS statistic, which might suggest that it cannot turn a nonrejection into a rejection. However, increasing this observation can also change the permutation distribution of the statistic, and, in the presence of ties, this change can be sufficient to reverse the rejection decision. The second strategy is to establish size control conditional on the pooled sample. However, even under the null hypothesis, the conditional rejection probability can exceed the nominal level. We illustrate the failure of both strategies in Section~\ref{sec:sd}.

The key to our argument is that, under the null hypothesis, we can generate the two independent samples by drawing compatible pairs and randomly assigning each pair to reveal either its first or its second component. We first establish the validity of the permutation test in this artificial experiment holding the pairs fixed (Lemma~\ref{lem:fixed}). We then show how to choose the distribution of the pairs to obtain the desired result for our original sampling problem (Theorem~\ref{thm:main}). To the best of our knowledge, the use of such an artificial experiment to establish the finite-sample validity of permutation tests for compatibility hypotheses is new.

\subsection{An Artificial Experiment}\label{sec:experiment}

In this subsection, we introduce an artificial experiment that serves as a theoretical device for establishing the validity of our permutation test. Within this experiment, we consider two tests. The first is an infeasible test that requires observing both components of each pair. The second is our permutation test applied to the observed component of each pair. Our goal is to establish the validity of the permutation test by comparing it with the infeasible one.

The artificial experiment is analogous to a completely randomized experiment with fixed potential outcomes. Specifically, consider $n=n_x+n_y$ fixed pairs $(x_1,y_1),\dots,(x_n,y_n)$ satisfying $y_i\in\Gamma(x_i)$ for every $i=1,\dots,n$. An assignment $a\in\A$ reveals
\begin{equation}
    w_i(a)=(1-a_i)x_i+a_iy_i~,\qquad i=1,\dots,n~,\label{eq:w_defn}
\end{equation}
and we write $w(a)=(w_1(a),\dots,w_n(a))$. The two components of each pair play the role of potential outcomes. We observe $x_i$ if pair $i$ is assigned to the $X$ group and $y_i$ if it is assigned to the $Y$ group. In this artificial experiment, we draw $A$ uniformly from $\A$ and observe $(A,w(A))$. Since each pair contributes exactly one observation, the experiment requires $n=n_x+n_y$ pairs, even when $n_x=n_y$.

We first consider the \emph{infeasible test}, which requires observing both components of every pair. With this information, we could compute the test statistic under each possible assignment using the values that the assignment would reveal. Specifically, let
\begin{equation}
    T^*(a)=T(a,w(a))\qquad\text{and}\qquad p^*(a)=\frac1{|\A|}\sum_{\tilde a\in\A}\ind\{T^*(\tilde a)\ge T^*(a)\}~.
    \label{eq:T_and_P_star}
\end{equation}
Thus, $p^*(a)$ is the upper tail probability of $T^*(a)$ under the randomization distribution of $T^*(A)$. Since the pairs are fixed, $A$ selects one entry uniformly at random from the fixed list of scores $(T^*(\tilde a):\tilde a\in\A)$. If we order the scores from largest to smallest, the assignment in position $j=1,\dots,|\A|$ has a $p$-value of at least $j/|\A|$, since the first $j$ scores all count, as do any subsequent ties. The infeasible test that rejects when $p^*(A)\le\alpha$ therefore has rejection probability at most $\alpha$.

We next consider the \emph{feasible test}, which uses only the observed component of each pair. The idea is simply to apply the permutation test introduced in Section~\ref{sec:test} to the $n$ observations revealed by the original assignment. Specifically, suppose that $a$ is the realized assignment. For each reassignment $\tilde a\in\A$, we keep the observed values $w(a)$ fixed and reallocate them to the two groups according to $\tilde a$. The resulting $p$-value is $p(a,w(a))$, as defined in \eqref{eq:pvalue}, and the feasible test rejects when $p(a,w(a))\le\alpha$.

The difference between the two tests lies in how they evaluate the test statistic under each reassignment $\tilde a$. Specifically,
\begin{align*}
\text{Feasible test:}\qquad & T(\tilde a,w(a))~,\\
\text{Infeasible test:}\qquad & T(\tilde a,w(\tilde a))=T^*(\tilde a)~.
\end{align*}

To illustrate how the two calculations compare, consider again the stochastic dominance example in Example~\ref{ex:sd}. Recall that $y_i\ge x_i$ for every $i$. For a pair reassigned from the $X$ group to the $Y$ group, the feasible test uses $x_i$ in place of $y_i$, which can only increase the empirical c.d.f.\ of the $Y$ group. Similarly, for a pair reassigned from the $Y$ group to the $X$ group, the feasible test uses $y_i$ in place of $x_i$, which can only decrease the empirical c.d.f.\ of the $X$ group. Consequently, for every reassignment $\tilde a$, the KS statistic computed by the feasible test is weakly larger than that computed by the infeasible test. This observation motivates the following condition.

\begin{assumption}\label{ass:comparison}
For all pairs $(x_1,y_1),\dots,(x_n,y_n)$ with $y_i\in\Gamma(x_i)$ for every $i=1,\dots,n$, and all $a,\tilde a\in\A$,
\[
T(\tilde a,w(a))\ge T(\tilde a,w(\tilde a))~,
\]
where $w(a)$ and $w(\tilde a)$ are defined according to \eqref{eq:w_defn}.
\end{assumption}

To see the role of Assumption~\ref{ass:comparison}, note that the feasible and infeasible $p$-values are given by
\begin{align*}
p(a,w(a))&=\frac1{|\A|}\sum_{\tilde a\in\A}\ind\{T(\tilde a,w(a))\ge T(a,w(a))\}~,\\
p^*(a)&=\frac1{|\A|}\sum_{\tilde a\in\A}\ind\{T(\tilde a,w(\tilde a))\ge T(a,w(a))\}~.
\end{align*}
Since both calculations use the same observed value $T(a,w(a))$, Assumption~\ref{ass:comparison} implies that each indicator in the first sum is weakly larger than its counterpart in the second. Thus, $p(a,w(a))\ge p^*(a)$, so the feasible test can reject only if the infeasible test rejects.

\begin{lemma}\label{lem:fixed}
Fix pairs $(x_1,y_1),\dots,(x_n,y_n)$ with $y_i\in\Gamma(x_i)$ for every $i$, and suppose that Assumption~\ref{ass:comparison} holds. Then,
\begin{enumerate}
    \item $p(a,w(a))\ge p^*(a)$ for every $a\in\A$,
    \item For every $\alpha\in(0,1)$,
\begin{equation}
    \frac1{|\A|}\sum_{a\in\A}\ind\{p(a,w(a))\le\alpha\}\le\alpha~.
    \label{eq:fixed}
\end{equation}
\end{enumerate}
\end{lemma}
Since $A$ is uniform on $\A$, the left-hand side of \eqref{eq:fixed} is the rejection probability of the permutation test in the artificial experiment. The proof in Appendix~\ref{app:proof-lemma} does not require Assumption~\ref{ass:invariance}.

This argument is analogous to the one that \citet[Theorem~1(a)]{caughey/etal:2023} use for bounded null hypotheses in a finite population with fixed potential outcomes. In Example~\ref{ex:sd}, with the $X$ group as the treated group, the individual effect of pair $i$ is $x_i-y_i\le0$ for every pair in the list.

\subsection{The Main Result}\label{sec:main-result}

In our original sampling problem, the observations were not randomly assigned to groups. Under the null hypothesis of compatibility, however, we can generate the two independent samples by the experiment in Section~\ref{sec:experiment} if we draw the pairs themselves at random. We show that the resulting permutation \(p\)-value has the same distribution as the one in our original sampling problem. This observation, together with Lemma~\ref{lem:fixed}, leads to our main result.

\begin{theorem}\label{thm:main}
Suppose that Assumptions~\ref{ass:invariance} and~\ref{ass:comparison} hold. Then, for every $n_x,n_y\ge1$ and $\alpha\in(0,1)$,
\begin{equation}\label{eq:main}
\sup_{P\in\mathbf P_0}P\{p(a_0,W)\le\alpha\}\le\alpha~.
\end{equation}
Moreover, \eqref{eq:main} also holds for $p_B(a_0,W)$ in Algorithm~\ref{alg:pB} for every $B\ge1$, with the probability also taken over the draws $A_1,\dots,A_B$.
\end{theorem}

The proof studies the same rejection event in two ways. Fix $P\in\mathbf P_0$ and let $Q\in\Q(P_X,P_Y)$ satisfy $Q\{Y\in\Gamma(X)\}=1$. Draw $n$ independent pairs $V=((X_1^\circ,Y_1^\circ),\dots,(X_n^\circ,Y_n^\circ))$ from $Q$ and, independently, draw $A$ uniformly from $\A$. Let $W(a)$ denote the vector revealed by $a$, with entries $W_i(a)=(1-a_i)X_i^\circ+a_iY_i^\circ$. Consider the event $\{p(A,W(A))\le\alpha\}$.

First, we condition on $A=a$ to connect this event to our original sampling problem. Since we use only one coordinate of each independent pair, placing the $X$ group first gives $n_x$ draws from $P_X$ followed by $n_y$ draws from $P_Y$, all independent. The reordered vector thus has the distribution of $W$, and the reordered assignment is $a_0$. By Assumption~\ref{ass:invariance}, reordering observations and labels together leaves the $p$-value unchanged. Since this holds for every $a$, averaging over the random assignment $A$ gives
\begin{equation}\label{eq:same-law}
p(A,W(A))\overset{d}{=}p(a_0,W)~.
\end{equation}

Second, we condition on $V$ to establish finite-sample validity in \eqref{eq:main}. With probability one, the pairs in $V$ are compatible and, conditional on $V$, the assignment remains uniform on $\A$. Lemma~\ref{lem:fixed} therefore bounds the conditional rejection probability by $\alpha$. Integrating over $V$ and using \eqref{eq:same-law} gives \eqref{eq:main}, since $P\in\mathbf P_0$ was arbitrary. 
Importantly, the researcher need never observe the pairs or know $Q$, as both are used exclusively in the proof. Appendices~\ref{app:proof-theorem} and~\ref{app:proof-algorithm} give the details for full enumeration and Algorithm~\ref{alg:pB}, respectively.

\begin{remark}\label{rem:studentize}
The choice of test statistic matters already for the finite-sample validity of the permutation test. This contrasts with settings in which the randomization hypothesis holds, where the permutation test controls size in finite samples for any test statistic \citep[Theorem~15.2.1]{lehmann/romano:05}; see also \citet{hoeffding:52}. It is also interesting in light of the role that studentization plays in establishing asymptotic validity when the randomization hypothesis fails \citep[see, e.g.,][]{chung/romano:13}, including for permutation tests under covariate-adaptive randomization \citep[Section~4.3]{bugni/canay/shaikh:18}.

In our setting, studentization may in fact be counterproductive. Consider again the stochastic dominance problem in Example~\ref{ex:sd}. A natural alternative to the KS statistic is the one-sided Cram\'er--von Mises statistic, which integrates the squared positive part of the difference between the two empirical c.d.f.s \citep[see, e.g.,][]{linton/song/whang:2010}. This statistic satisfies Assumptions~\ref{ass:invariance} and~\ref{ass:comparison} for the same reasons as the KS statistic. A natural way to standardize it is to divide it by the integrated estimated variance of the difference between the two empirical c.d.f.s. When $n_x=n_y$, this yields a one-sided analog of the nonparametric $F$-statistic proposed by \citet{rizzo/szekely:2010} for testing equality of distributions. Although this standardization preserves Assumption~\ref{ass:invariance}, it can violate Assumption~\ref{ass:comparison} and compromise finite-sample validity. In particular, Appendix~\ref{supp:welch2} provides an example satisfying \eqref{eq:sd} in which the permutation test based on the standardized Cram\'er--von Mises statistic rejects with probability strictly greater than the nominal level $\alpha$. Standardization does not always break Assumption~\ref{ass:comparison}, however; the weighted statistic in Section~\ref{sec:iv} satisfies it.
\end{remark}

\subsection{Stochastic Dominance}\label{sec:sd}

We now return to the problem of testing whether $P_Y$ first-order stochastically dominates $P_X$, as defined in \eqref{eq:sd}. As shown in Example~\ref{ex:sd}, this hypothesis is equivalent to the compatibility hypothesis with $\Gamma(x)=[x,\infty)$, regardless of whether $P_X$ and $P_Y$ have atoms. Since the one-sided KS statistic in \eqref{eq:ks} satisfies Assumptions~\ref{ass:invariance} and~\ref{ass:comparison} (see Appendix~\ref{app:proof-ks}), Theorem~\ref{thm:main} implies that the one-sided permutation KS test, with ties left as observed, satisfies
\begin{equation}\label{eq:ks-valid}
\sup\big\{P\{p(a_0,W)\le\alpha\}:P\in\mathbf P\text{ and }F_Y(t)\le F_X(t)\text{ for all }t\in\R\big\}\le\alpha
\end{equation}
for every $n_x,n_y\ge1$ and $\alpha\in(0,1)$. The same bound holds for $p_B(a_0,W)$ in Algorithm~\ref{alg:pB}.\footnote{The result is also useful in asymptotic analyses. In the conditional stochastic dominance problem of \citet[Section~5.3]{bugni/canay/kim:25}, the limit experiment consists of two independent samples of fixed sizes from the conditional distributions at the target point, so \eqref{eq:ks-valid} applies to the permutation KS test in that limit experiment, even when these distributions have atoms.}

To appreciate the role of the artificial experiment in establishing \eqref{eq:ks-valid}, we revisit the two alternative proof strategies discussed at the beginning of this section. The first is to compare the rejection probability under stochastic dominance with that under equality of distributions, where the pooled observations are exchangeable.

To make this comparison, we use the quantile construction in Example~\ref{ex:sd} to generate the $Y$ sample together with an i.i.d.\ sample $Y_1^*,\dots,Y_{n_y}^*$ from $P_X$, independently of the $X$ sample, so that $Y_i\ge Y_i^*$ almost surely for every $i=1,\dots,n_y$. Let $W^*$ denote the vector obtained by replacing each $Y_i$ in $W$ with $Y_i^*$. Thus, all observations in $W^*$ are i.i.d.\ with distribution $P_X$. Since increasing observations in the $Y$ sample can only lower its empirical c.d.f.,
\begin{equation}\label{eq:stat-order}
T(a_0,W)\le T(a_0,W^*)~,
\end{equation}
whether or not the distributions have atoms.

If both distributions are continuous, the pooled observations are distinct with probability one. As $t$ passes each observation, $\hat F_{Y,a}(t)-\hat F_{X,a}(t)$ rises by $1/n_y$ or falls by $1/n_x$ according to its group. The KS statistic therefore depends only on the sequence of group labels in the ordered sample. Since full enumeration visits each such sequence once, the permutation distribution is the same for $W$ and $W^*$. By \eqref{eq:stat-order}, $p(a_0,W)\ge p(a_0,W^*)$, so rejection with $W$ implies rejection with $W^*$, which has probability at most $\alpha$ because $W^*$ is exchangeable. Equality is thus least favorable among continuous distributions satisfying \eqref{eq:sd}, as established by \citet[Lemmas~1 and~2]{bugni/canay/kim:25}.

The previous argument breaks down in the presence of ties. Tied observations enter the empirical c.d.f.s together, so changing the tie pattern can change the permutation distribution even when the observed statistic remains unchanged, as the following example illustrates.

\begin{example}\label{ex:ties}
Let $n_x=n_y=4$, $\alpha=1/10$, and fix the $X$ sample at $(1,3,3,3)$. Increasing one observation in the $Y$ sample from one to two changes the decision.
\[
\begin{array}{cccc}
Y\text{ sample}&\text{KS statistic}&p\text{-value}&\text{Reject}\\ \hline
(1,1,2,2)&3/4&8/70&\text{No}\\
(1,2,2,2)&3/4&5/70&\text{Yes}
\end{array}
\]
In the first row, a statistic of at least $3/4$ requires all three ones in the $Y$ group or all three threes in the $X$ group. Each event contains five assignments, and two belong to both. In the second row only two ones remain, so only the latter event is possible.

The two rows can arise jointly with positive probability as $W^*$ and $W$, respectively, under the quantile construction, for instance with the distributions in Example~\ref{ex:pool} below.
\end{example}

Example~\ref{ex:ties} shows that we cannot establish the desired ordering of rejection probabilities by comparing rejection decisions realization by realization under the quantile construction. Our proof avoids this difficulty by comparing the feasible and infeasible $p$-values in the artificial experiment, as established in Lemma~\ref{lem:fixed}.

The second strategy is to establish size control conditional on the pooled sample, i.e., the unordered collection of observed values with their multiplicities. Under equality of distributions, the conditional distribution of the statistic is its permutation distribution \citep[Theorem~15.2.2]{lehmann/romano:05}. Under stochastic dominance, however, the conditional rejection probability can exceed $\alpha$, as the following example illustrates.

\begin{example}\label{ex:pool}
Let $P_X$ and $P_Y$ assign probabilities $(0.30,0.35,0.35)$ and $(0.02,0.63,0.35)$ to the points $1$, $2$, and $3$. Their c.d.f.s at these points are $(0.30,0.65,1)$ and $(0.02,0.65,1)$, so \eqref{eq:sd} holds, with equality at $2$. Let $n_x=n_y=3$, $\alpha=1/20$, and consider a pooled sample with three twos and three threes. Only one of the $20$ assignments, the one that places all three twos in the $Y$ group, leads to rejection. Given this pooled sample, however, the conditional probability that all three twos come from the $Y$ sample is $729/6524\approx11.17\%$,\footnote{The KS statistic equals one when all three twos are in the $Y$ group and is at most $1/3$ otherwise. Given the pooled sample, moving a two from the $X$ group to the $Y$ group and a three in the opposite direction multiplies the likelihood by $P_Y\{2\}P_X\{3\}/(P_Y\{3\}P_X\{2\})=9/5$, so the probability of $j$ twos in the $Y$ group is proportional to $\binom3j^2(9/5)^j$, and $(9/5)^3/\sum_{j=0}^3\binom3j^2(9/5)^j=729/6524$.} while the unconditional rejection probability is about $1.18\%$.

The absence of ones from the pool is informative. Among observations equal to two or three, $P_Y$ puts relatively more mass on two than $P_X$ does. Thus, the twos in this pool are more likely to come from the $Y$ sample, even though $Y$ stochastically dominates $X$.
\end{example}

Example~\ref{ex:pool} shows that we cannot establish finite-sample validity by controlling the rejection probability conditional on the pooled sample. The proof of Theorem~\ref{thm:main} avoids this difficulty by conditioning instead on the compatible pairs in the artificial experiment. Conditional on these pairs, the assignment is uniformly distributed over $\A$, while the pooled sample itself can vary with the assignment.

\section{Constructing a Test Statistic}\label{sec:transport}
Up to this point, we have taken the test statistic as given. Step~2 of the template in Section~\ref{sec:template} then requires us to check that it satisfies Assumptions~\ref{ass:invariance} and~\ref{ass:comparison}. In Example~\ref{ex:sd}, the one-sided KS statistic is a natural choice that satisfies both assumptions (Section~\ref{sec:sd}). As illustrated in Remark~\ref{rem:studentize}, however, even a natural choice can fail to satisfy Assumption~\ref{ass:comparison}. In this section, we show that once the researcher chooses which of the restrictions implied by \(\Gamma\) the statistic should check, the construction of a test statistic satisfying both assumptions is automatic.

Our construction comes from a connection with optimal transport, which we develop in Appendix~\ref{app:spaces}. Consider transporting $P_X$ to $P_Y$ when every incompatible pair has unit cost and every compatible pair has zero cost, so that the cost of a joint distribution is the probability with which it violates the restriction. The dual of this problem involves the inequalities
\begin{equation}\label{eq:ineq}
P_X(C)\le P_Y(\Gamma(C))~,
\end{equation}
where $\Gamma(C)=\bigcup_{x\in C}\Gamma(x)$ is the set of values compatible with at least one point in $C$. Each one of these inequalities holds under the null hypothesis. Indeed, if $y\in\Gamma(x)$, then
\begin{equation}\label{eq:pointwise}
\ind\{x\in C\}\le\ind\{y\in\Gamma(C)\}\qquad\text{for every set }C~,
\end{equation}
and taking expectations under a compatible joint distribution gives \eqref{eq:ineq} whenever $C$ and $\Gamma(C)$ are Borel. Conversely, when the graph of $\Gamma$ is closed, optimal transport duality implies that $P_X$ and $P_Y$ are compatible whenever \eqref{eq:ineq} holds for every compact $C$ (Appendix~\ref{app:characterization}). Appendix~\ref{app:spaces} also uses this connection to extend our framework to samples that take values in different spaces, as in the entry games studied by \citet{li/henry:26}.

The inequalities in \eqref{eq:ineq} suggest constructing a test statistic based on the largest violation among a given collection of these inequalities. Let $\C$ be a family of Borel sets with Borel images, chosen in advance, and let
\begin{equation}\label{eq:restricted}
\delta_\C(P_X, P_Y)=\sup_{C\in\C}\{P_X(C)-P_Y(\Gamma(C))\}~,
\end{equation}
which is non-positive under the null hypothesis. For now, we take $\C$ as given and defer a discussion of its choice to the end of this section. In our applications, the choice of $\C$ is straightforward. In Example~\ref{ex:sd}, for instance, the half-lines $(t,\infty)$ lead to the one-sided KS statistic, as we show below.

Replacing the probabilities in \eqref{eq:restricted} with sample shares gives the largest violation in the sample, $\delta_\C(\hat P_{X,a_0},\hat P_{Y,a_0})$. To use it in a permutation test, we must specify what an observation contributes after it is reassigned to the other group. Each indicator is evaluated once, at the observed value, with the rule of the sample from which the observation comes. For a finite family $\C=\{C_1,\dots,C_m\}$, this gives an array with one row for each observation and one column for each set,
\[
\begin{array}{c|ccc}
 & C_1 & \cdots & C_m\\ \hline
X_1 & \ind\{X_1\in C_1\} & \cdots & \ind\{X_1\in C_m\}\\
\vdots & \vdots & & \vdots\\
X_{n_x} & \ind\{X_{n_x}\in C_1\} & \cdots & \ind\{X_{n_x}\in C_m\}\\ \hline
Y_1 & \ind\{Y_1\in\Gamma(C_1)\} & \cdots & \ind\{Y_1\in\Gamma(C_m)\}\\
\vdots & \vdots & & \vdots\\
Y_{n_y} & \ind\{Y_{n_y}\in\Gamma(C_1)\} & \cdots & \ind\{Y_{n_y}\in\Gamma(C_m)\}
\end{array}~.
\]
In column $j$, the difference between the mean of the first block and the mean of the second is the sample violation for $C_j$, and the statistic is the largest of these differences. The permutation test constructs this array once and moves entire rows. For each assignment $a\in\A$, it divides the rows into the two groups that $a$ forms, as in \eqref{eq:groups}, computes the difference between the group means in each column, and takes the largest difference. A row from the $Y$ sample that an assignment places in the $X$ group therefore keeps its indicators of $\Gamma(C_j)$. 

Two examples illustrate why the indicators may differ across samples. In the entry game of Appendix~\ref{app:entry}, each observed market yields a single realized entry profile, whereas each simulated market yields a set of equilibrium entry profiles. An observed market contributes a one if its realized entry profile belongs to $C_j$, while a simulated market contributes a one if its set of equilibrium entry profiles intersects $C_j$. A second example arises in the Jobs First application when we retain mixed quarters (Appendix~\ref{sec:app-mixed}). For a given set of states $C_j$, an observation from the Aid to Families with Dependent Children (AFDC) program contributes a one if its state belongs to $C_j$, while an observation from the Jobs First program contributes a one if its state belongs to $C_j\cup M$, where $M$ denotes the set of mixed states.

For an arbitrary family $\C$, row $i$ has one entry for each $C\in\C$,
\begin{equation}\label{eq:rows}
v_i(C)=\begin{cases}
\ind\{w_i\in C\} & \text{if } i\le n_x~,\\
\ind\{w_i\in\Gamma(C)\} & \text{if } i>n_x~,
\end{cases}
\end{equation}
and we write $v=v(w)$ for the collection of rows. For $a\in\A$, let
\begin{equation}\label{eq:row-stat}
D_C(a,v)=\frac1{n_x}\sum_{i=1}^n(1-a_i)\,v_i(C)-\frac1{n_y}\sum_{i=1}^na_i\,v_i(C)
\qquad\text{and}\qquad
T(a,v)=\sup_{C\in\C}D_C(a,v)~.
\end{equation}
At the observed assignment, $T(a_0,v(w))=\delta_\C(\hat P_{X,a_0},\hat P_{Y,a_0})$. We write $p(a,v(w))$ for the $p$-value in \eqref{eq:pvalue} computed with $T(\cdot,v(w))$, and Algorithm~\ref{alg:pB} applies with $T_j=T(A_j,v(w))$.

The array also shows that the statistic depends on the sets in $\C$ only through their indicators at the $n$ sample points. A set enters only through its column, and two sets with the same column give the same difference under every assignment. It therefore suffices to keep one set for each distinct column. Since a column consists of $n$ zeros and ones, there are at most $2^n$ distinct columns, even when $\C$ is infinite. Example \ref{ex:sd} below illustrates this. 

The construction simplifies considerably when $\Gamma(C)=C$ for every $C\in\C$, as the two rules in \eqref{eq:rows} then coincide. In this case, permuting the rows of the array is equivalent to permuting the original observations, so that, for every assignment $a\in\A$,
\begin{equation}\label{eq:upper-stat}
T(a,v(w))=\delta_\C(\hat P_{X,a},\hat P_{Y,a})~.
\end{equation}
When $x\in\Gamma(x)$ for every $x$, the condition $\Gamma(C)=C$ holds exactly when $C$ is an \emph{upper set}, meaning that $x\in C$ and $y\in\Gamma(x)$ imply $y\in C$. This is the case in all three applications in the main text, but it fails in the two examples above.

We now illustrate how the general construction recovers the one-sided KS statistic introduced in Example~\ref{ex:sd}.

\begin{examplecont}{ex:sd}
The correspondence $\Gamma(x)=[x,\infty)$ is the usual order on $\R$, and each half-line $C_t=(t,\infty)$ is an upper set. For every assignment,
\[
D_{C_t}(a,v(w))=\big(1-\hat F_{X,a}(t)\big)-\big(1-\hat F_{Y,a}(t)\big)
=\hat F_{Y,a}(t)-\hat F_{X,a}(t)~.
\]
The column of $C_t$ changes only when $t$ crosses a value in the pooled sample, so it suffices to evaluate this difference at these values,
\[
T(a,v(w))=\sup_{t\in\R}\big\{\hat F_{Y,a}(t)-\hat F_{X,a}(t)\big\}
=\max_{1\le i\le n}\big\{\hat F_{Y,a}(w_i)-\hat F_{X,a}(w_i)\big\}~.
\]
The first equality shows that we recover the KS statistic in \eqref{eq:ks} for every assignment, and the second establishes measurability.
\end{examplecont}

Appendix~\ref{app:proof-corollary} derives the following size guarantee from Theorem~\ref{thm:main}.

\begin{corollary}\label{cor:rows}
Let $\C$ be a class of Borel sets with Borel images, let the rows be as in \eqref{eq:rows}, and let $T$ be as in \eqref{eq:row-stat}. Suppose that $w\mapsto T(a,v(w))$ is Borel measurable for every $a\in\A$. Then, for every $n_x,n_y\ge1$ and $\alpha\in(0,1)$,
\[
\sup_{P\in\mathbf P_0}P\{p(a_0,v(W))\le\alpha\}\le\alpha~,
\]
and the same bound holds for $p_B(a_0,v(W))$ in Algorithm~\ref{alg:pB} for every $B\ge1$, with the probability also taken over the draws $A_1,\dots,A_B$.
\end{corollary}

The measurability condition holds when $\C$ is countable, and more generally when a fixed countable subclass of $\C$ gives the same supremum for every input. The intuition for validity comes from \eqref{eq:pointwise}. In the artificial experiment of Section~\ref{sec:experiment}, each compatible pair $(x_i,y_i)$ has two possible rows, and the row of $x_i$ is weakly smaller than the row of $y_i$ in every column. For a fixed reassignment $\tilde a$, the infeasible statistic uses the smaller row for every pair in the $X$ group and the larger row for every pair in the $Y$ group. This minimizes the difference in every column simultaneously, so the rows revealed by any other assignment can only increase the statistic, as Assumption~\ref{ass:comparison} requires.

Under the classical randomization hypothesis, the researcher is free to choose the test statistic while retaining finite-sample size control. Within the construction of this section, Corollary~\ref{cor:rows} gives the researcher the same freedom in choosing the family $\C$ in advance. Even a single nontrivial set suffices for size control. The choice of $\C$ therefore matters only for power. To detect every departure from compatibility in the population, we need $\delta_\C(P_X,P_Y)>0$ whenever $P_X$ and $P_Y$ are not compatible.\footnote{When the graph of $\Gamma$ is closed, the family of all compact sets has this property, and when $y\in\Gamma(x)$ also defines a reflexive and transitive relation, so does the family of all Borel upper sets (Appendix~\ref{app:characterization}).}

A richer family is not necessarily better in finite samples. Example~\ref{ex:equality} in Appendix~\ref{app:transport-test} considers testing equality of two distributions on the real line. The family of all compact sets characterizes this null hypothesis, but when the observations are distinct, the values in the $X$ group of any assignment form a compact set that contains none of the values in the $Y$ group. The statistic therefore equals one for every assignment, and the test never rejects, whereas the test based on half-lines has power against the same alternative. Section~\ref{sec:power} relates the power of the test to the size of $\delta_\C(P_X,P_Y)$.

\section{Instrument Validity}\label{sec:iv}

\citet{kitagawa:15} proposes a test of instrument validity in the local average treatment effect (LATE) model of \citet{imbens/angrist:94}, with a binary treatment and a binary instrument. His statistic measures the largest violation of a set of inequalities indexed by intervals of outcome values, and his critical value comes from a bootstrap of the pooled sample. In this section, we retain his statistics, both the unweighted statistic in his eq.~(2.2) and the variance-weighted statistic in his eq.~(2.1), and modify only the procedure for computing critical values. Specifically, we obtain critical values by permuting the observed treatment--outcome pairs across the two instrument groups. The resulting test controls size in finite samples for arbitrary group sizes, with or without ties. We follow the steps of the template in Section~\ref{sec:template}.

\subsection{Instrument Validity as Compatibility}\label{sec:iv-null}

We observe i.i.d.\ copies of $(Z,D,R)$, where $Z\in\{0,1\}$ is the instrument, $D\in\{0,1\}$ indicates treatment, and $R\in\R$ is the outcome. We assume that both values of $Z$ occur with positive probability, and we condition throughout on the vector of observed instruments. We take the treatment--outcome pairs $(D_i,R_i)$ with $Z_i=0$ and $Z_i=1$ to form the $X$ and $Y$ samples, respectively. Conditional on the instruments, these are two independent i.i.d.\ samples from $P_X$ and $P_Y$, respectively, where $P_X$ and $P_Y$ denote the conditional distributions of $(D,R)$ given $Z=0$ and $Z=1$, respectively. An important feature of this application is that a positive first stage, i.e., $P\{D=1\mid Z=1\}>P\{D=1\mid Z=0\}$, implies that $P_X\ne P_Y$. Consequently, the pooled treatment--outcome pairs are not exchangeable, and the usual justification for the permutation test does not apply (Section~\ref{sec:test}).

Let $D(0)$ and $D(1)$ denote the potential treatments under the two values of the instrument, and let $R(0)$ and $R(1)$ denote the potential outcomes under the two treatments. By indexing potential outcomes by treatment status alone, we impose the exclusion restriction. The null hypothesis in \citet[p.~2044]{kitagawa:15} is
\begin{equation}\label{eq:H0-iv}
\begin{aligned}
H_0^{\rm IV}:\ \ &(Z,D,R)\overset{d}{=}\big(Z,D(Z),R(D(Z))\big)\ \text{ for some }\big(D(0),D(1),R(0),R(1)\big)\\
&\text{that is independent of $Z$ and satisfies $D(1)\ge D(0)$ almost surely}~.
\end{aligned}
\end{equation}

We now show that $H_0^{\rm IV}$ is equivalent to a compatibility hypothesis of the form in \eqref{eq:P0}, thereby completing Step~1 of the template in Section~\ref{sec:template}. To establish the first implication, suppose that $H_0^{\rm IV}$ holds and consider a joint distribution of potential treatments and outcomes that rationalizes the observed distribution. By independence of the instrument, the pairs $(D(0),R(D(0)))$ and $(D(1),R(D(1)))$ have marginal distributions $P_X$ and $P_Y$, respectively. The exclusion restriction implies that a change in the instrument that leaves a unit's treatment status unchanged must also leave its outcome unchanged. Monotonicity implies that, as the instrument changes from zero to one, the only possible change in treatment status is from untreated to treated, in which case the change in outcome is unrestricted. Letting $x$ and $y$ denote realizations of the two pairs, respectively, these restrictions imply that $y\in\Gamma(x)$, where
\begin{equation}\label{eq:iv-gamma}
\Gamma(0,r)=\{(0,r)\}\cup(\{1\}\times\R)\qquad\text{and}\qquad\Gamma(1,r)=\{(1,r)\}~.
\end{equation}
The joint distribution of the two pairs therefore constitutes a compatible coupling of $P_X$ and $P_Y$. It follows that $H_0^{\rm IV}$ implies the compatibility hypothesis in \eqref{eq:P0} with $\Gamma$ as in \eqref{eq:iv-gamma}

To establish the converse, suppose that $P_X$ and $P_Y$ are compatible under the correspondence in \eqref{eq:iv-gamma}. For any $d\in\{0,1\}$ and interval $J\subseteq\R$, let $B_d(J)=\{d\}\times J$. By \eqref{eq:iv-gamma}, under any compatible coupling of $X$ and $Y$, we have $Y\in B_1(J)$ whenever $X\in B_1(J)$ and $X\in B_0(J)$ whenever $Y\in B_0(J)$, almost surely.
Taking probabilities,
\begin{equation}\label{eq:iv-ineq}
P_X(B_1(J))\le P_Y(B_1(J))\qquad\text{and}\qquad P_Y(B_0(J))\le P_X(B_0(J))~.
\end{equation}
Note that these are joint probabilities of treatment and outcome within an instrument group, not probabilities conditional on treatment status. They are the restrictions in \citet[eq.~(1.1)]{kitagawa:15}, which he states for all Borel sets, following \citet{balke/pearl:97} and \citet{heckman/vytlacil:05}, and which his statistic evaluates on intervals. By his Proposition~1.1(i), these inequalities for all Borel sets imply $H_0^{\rm IV}$, and Appendix~\ref{app:proof-iv} shows that intervals suffice, even when the outcome has atoms.

Combining these derivations, we obtain
\[
H_0^{\rm IV}\quad\Longleftrightarrow\quad P_X\text{ and }P_Y\text{ are compatible}\quad\Longleftrightarrow\quad\eqref{eq:iv-ineq}\text{ holds for every interval }J~.
\]
The first equivalence completes Step~1 of the template.

\subsection{Permuting Treatment--Outcome Pairs}\label{sec:iv-test}

For Step~2, we take the largest violation of the sample analogues of the inequalities in
\begin{equation}\label{eq:iv-stat}
T(a,w)=\max\Big\{0,\ \sup_J\big[\hat P_{X,a}(B_1(J))-\hat P_{Y,a}(B_1(J))\big],\ \sup_J\big[\hat P_{Y,a}(B_0(J))-\hat P_{X,a}(B_0(J))\big]\Big\}~,
\end{equation}
where both suprema are over intervals $J\subseteq\R$. This is the statistic that the construction in Section~\ref{sec:transport} delivers when $\C$ consists of the upper sets $B_1(J)$ and $B_0(J)^c$, together with the empty set. At the observed assignment, this is the unweighted statistic in \citet[eq.~(2.2)]{kitagawa:15} divided by $(n_xn_y/n)^{1/2}$. This factor is the same for every assignment, so it does not affect the $p$-value, and we drop it from the weighted statistic as well. For a set $B$, let
\[
\hat\sigma_a^2(B)=\frac{n_y}{n}\,\hat P_{X,a}(B)\big(1-\hat P_{X,a}(B)\big)+\frac{n_x}{n}\,\hat P_{Y,a}(B)\big(1-\hat P_{Y,a}(B)\big)~.
\]
Given a trimming constant $\xi>0$ fixed in advance, the weighted statistic in \citet[eq.~(2.1)]{kitagawa:15} is then
\begin{equation}\label{eq:iv-weighted}
T_\xi(a,w)=\max\bigg\{0,\ \sup_J\frac{\hat P_{X,a}(B_1(J))-\hat P_{Y,a}(B_1(J))}{\max\{\xi,\hat\sigma_a(B_1(J))\}},\ \sup_J\frac{\hat P_{Y,a}(B_0(J))-\hat P_{X,a}(B_0(J))}{\max\{\xi,\hat\sigma_a(B_0(J))\}}\bigg\}~.
\end{equation}
Remark~\ref{rem:studentize} shows that studentization can invalidate Assumption~\ref{ass:comparison}. In the present setting, however, both the unweighted and weighted statistics satisfy this assumption. Since $B_1(J)$ and $B_0(J)^c$ are upper sets, replacing $w(\tilde a)$ with $w(a)$ weakly increases the first share in each numerator and weakly decreases the second, and each standardized difference in \eqref{eq:iv-weighted} is nondecreasing in the first share and nonincreasing in the second, even though the denominator is recomputed under every assignment. This gives the comparison required by Assumption~\ref{ass:comparison} (Appendix~\ref{app:proof-iv}).

In Step~3, we apply Algorithm~\ref{alg:pB} by permuting treatment--outcome pairs across the two instrument groups. Both critical values are computed from the same pooled sample. \citet[Algorithm~2.1]{kitagawa:15} draws the two groups from it with replacement and rejects when the statistic exceeds the empirical $1-\alpha$ quantile of the bootstrap statistics, whereas each draw of Algorithm~\ref{alg:pB} splits the same $n$ pairs into groups of sizes $n_x$ and $n_y$ without replacement. As in Section~\ref{sec:transport}, only the observations an interval contains matter, so within each treatment status it suffices to consider closed intervals whose endpoints are observed outcomes.

To state the result, let $\mathbf Z=(Z_1,\dots,Z_n)$ and $W=(W_1,\dots,W_n)$ with $W_i=(D_i,R_i)$, and compute the $p$-value in \eqref{eq:pvalue}, or $p_B$ in Algorithm~\ref{alg:pB}, with $\mathbf Z$ as the reference assignment, so that $n_x=n-\sum_iZ_i$ and $n_y=\sum_iZ_i$. We write these $p$-values as $p(\mathbf Z,W)$ and $p_B(\mathbf Z,W)$, and set both equal to one when all the instruments are equal.

\begin{corollary}\label{cor:iv}
Let $(Z_i,D_i,R_i)$, $i=1,\dots,n$, be i.i.d.\ with a distribution that satisfies $H_0^{\rm IV}$, and let $T$ be the statistic in \eqref{eq:iv-stat} or the one in \eqref{eq:iv-weighted} with $\xi>0$. Then, for every $\mathbf z\in\{0,1\}^n$ and $\alpha\in(0,1)$,
\begin{equation}
P\{p(\mathbf Z,W)\le\alpha\mid\mathbf Z=\mathbf z\}\le\alpha~,    \label{eq:iv}
\end{equation}
and the same bound holds for $p_B(\mathbf Z,W)$ for every $B\ge1$, with the probability also taken over the draws $A_1,\dots,A_B$. Consequently, $P\{p(\mathbf Z,W)\le\alpha\}\le\alpha$ and $P\{p_B(\mathbf Z,W)\le\alpha\}\le\alpha$.
\end{corollary}

The conditioning in \eqref{eq:iv} is on the instruments only, so treatments and outcomes remain random. If all instruments are equal, the result follows immediately from our convention that both $p$-values equal one. Otherwise, conditional on $\mathbf Z=\mathbf z$, the two samples are independent i.i.d.\ samples from $P_X$ and $P_Y$, respectively.  Under $H_0^{\rm IV}$, these distributions are compatible, placing us in the setting of Section~\ref{sec:problem}. Since both  statistics satisfy Assumptions~\ref{ass:invariance} and~\ref{ass:comparison}, Theorem~\ref{thm:main} applies.

Corollary~\ref{cor:iv} establishes finite-sample validity for every sample size, every pair of group sizes, and every distribution satisfying $H_0^{\rm IV}$, with or without ties. In contrast, \citet[Theorem~2.1(i)]{kitagawa:15} establishes that his bootstrap test has asymptotic size at most $\alpha$ for $\alpha\in(0,1/2)$, uniformly over a class of distributions satisfying his Condition~RG, provided that the fraction of observations with $Z=1$ converges to a limit strictly between zero and one. Corollary~\ref{cor:iv} requires neither of these conditions and holds for every $\alpha\in(0,1)$. 

\subsection{Simulations}\label{sec:iv-sim}

We compare the finite-sample performance of the permutation and bootstrap tests, holding the statistic fixed. We first examine size control under a range of distributions satisfying $H_0^{\rm IV}$ and then investigate power under selected alternatives.

We consider two data-generating processes (DGPs) satisfying $H_0^{\rm IV}$, one with a continuous outcome and the other with a binary outcome. In both DGPs, a fraction $s$ of the population consists of compliers, and the remaining fraction is split equally between always-takers and never-takers. We set $R(0)=R(1)$ and draw their common value from a distribution $G$ for compliers and a distribution $F$ for always-takers and never-takers. The instrument is independent of compliance types and potential outcomes. In the continuous DGP, $F$ and $G$ are uniform distributions on $[0,1]$ and $[2,3]$, respectively. In the binary DGP, $F$ and $G$ are point masses at zero and one, respectively.

These DGPs allow us to vary the strength of the first stage while keeping some of the inequalities in \eqref{eq:iv-ineq} binding. In particular, the first stage is $s$, and the slack in each inequality in \eqref{eq:iv-ineq} is $sG(J)$. When $s=0$, all inequalities bind and $P_X=P_Y$. When $s>0$, the inequalities continue to bind for every interval $J$ such that $G(J)=0$. Both DGPs satisfy Condition~RG in \citet{kitagawa:15}, and our choice of equal group sizes satisfies his condition on the fraction of observations with $Z=1$.

To examine power, we modify the continuous DGPs described above. Conditional on $Z=1$, we transfer probability mass $h$ from treated units with outcomes drawn from $F$ to treated units with outcomes drawn from $G$. This modification leaves the first stage unchanged but violates $H_0^{\rm IV}$ whenever $h>0$. In particular, for any interval $J$ containing the support of $F$ and disjoint from the support of $G$, we have $P_X(B_1(J))-P_Y(B_1(J))=h$. Thus, $h$ measures the largest violation of the inequalities in \eqref{eq:iv-ineq}.

In all simulations, we set $n_x=n_y$. For each DGP and sample size, we conduct 20,000 Monte Carlo replications, evaluating all four tests on the same simulated samples. For each sample, we compute both statistics, setting $\xi=0.10$ for the weighted one, at the upper end of the range recommended by \citet[p.~2051]{kitagawa:15}. Each critical value uses 999 draws, from Algorithm~\ref{alg:pB} for the permutation test and from \citet[Algorithm~2.1]{kitagawa:15} for the bootstrap test. Table~\ref{tab:iv-sim} reports rejection percentages.

\begin{table}[t]
\centering
\caption{Rejection percentages at the 5\% level}\label{tab:iv-sim}
\begin{tabular*}{\linewidth}{@{\extracolsep{\fill}}lrrrcccc@{}}
\toprule
&&&&\multicolumn{2}{c}{Unweighted}&\multicolumn{2}{c}{Weighted ($\xi=0.10$)}\\
\cmidrule(lr){5-6}\cmidrule(l){7-8}
Outcome & $n_x=n_y$ & $s$ & $h$ & Perm. & Boot. & Perm. & Boot.\\
\midrule
Continuous & 25 & 0 & 0 & 3.60 & 4.77 & 4.05 & 7.13\\
Continuous & 25 & 0.05 & 0 & 3.06 & 4.03 & 3.47 & 6.01\\
Continuous & 50 & 0.05 & 0 & 3.29 & 4.38 & 4.40 & 6.38\\
Continuous & 25 & 0.20 & 0 & 1.94 & 2.71 & 2.54 & 4.44\\
Binary & 25 & 0.05 & 0 & 3.23 & 4.15 & 3.63 & 3.94\\
\addlinespace
Continuous & 25 & 0.05 & 0.10 & 6.33 & 8.05 & 6.96 & 10.56\\
Continuous & 25 & 0.05 & 0.20 & 13.73 & 17.16 & 14.61 & 20.21\\
Continuous & 50 & 0.05 & 0.20 & 30.61 & 34.92 & 28.12 & 33.69\\
\bottomrule
\end{tabular*}
\begin{minipage}{\linewidth}\footnotesize\smallskip
Notes: Perm.\ is Algorithm~\ref{alg:pB} and Boot.\ is \citet[Algorithm~2.1]{kitagawa:15}, each with 999 draws. The first stage is $s$, and $h$ is the largest violation of \eqref{eq:iv-ineq}, so rows with $h=0$ are null distributions. The treated outcome measure for $Z=1$ changes by $h(G-F)$, so the left side less the right side of the first inequality in \eqref{eq:iv-ineq} equals $hF(J)-(s+h)G(J)$, which equals $h$ on an interval that contains the support of $F$ and no point of the support of $G$. Each row uses 20,000 samples. Monte Carlo standard errors near 5\% are about 0.15 percentage points.
\end{minipage}
\end{table}

Table~\ref{tab:iv-sim} reveals several patterns. First, consistent with Corollary~\ref{cor:iv}, the rejection frequencies of both permutation tests are below the nominal level of 5\% in every design satisfying the null hypothesis. The unweighted bootstrap test is also conservative throughout. In contrast, the weighted bootstrap test overrejects in some continuous designs. For example, when $s=0.05$ and $n_x=n_y=50$, the weighted bootstrap test rejects 6.38\% of the time, compared with 4.40\% for the corresponding permutation test. The difference of 1.98 percentage points is large relative to Monte Carlo error. A similar pattern emerges with 25 observations per group. The weighted bootstrap test is conservative, however, in the binary design and in the continuous design with $s=0.20$.

Second, under every alternative hypothesis considered in Table~\ref{tab:iv-sim}, both permutation tests reject less often than their bootstrap counterparts. For the unweighted statistic, this happens even though both tests are conservative under the corresponding null distribution. For example, when $n_x=n_y=50$ and $h=0.20$, the permutation and bootstrap tests reject 30.61\% and 34.92\% of the time, respectively. For the weighted statistic, the comparison of raw power should be read alongside the bootstrap's higher rejection rates under the null hypothesis. 

\section{Revealed Preference and Connecticut's Jobs First Experiment}\label{sec:application}

\citet{kline/tartari:16}, KT hereafter, use the randomized evaluation of Connecticut's Jobs First welfare reform to bound the fractions of women who respond to it along several labor supply and welfare participation margins. Their bounds rest on a revealed preference model that places testable restrictions on the data. We show that these restrictions form a compatibility hypothesis and test them by following the three steps of the template in Section~\ref{sec:template}.

\subsection{Connecticut's Jobs First Experiment}\label{sec:app-experiment}

\begin{figure}[t]
\centering
\includegraphics[width=0.8\linewidth]{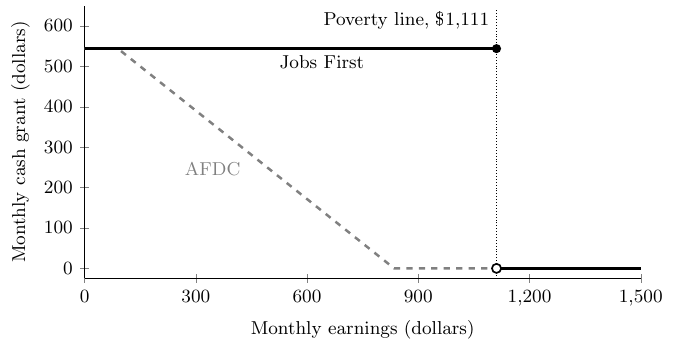}
\caption{Monthly cash grant under AFDC and Jobs First}\label{fig:jf-grants}
\begin{minipage}{\linewidth}\footnotesize\smallskip
Notes: Grants as a function of reported monthly earnings for a woman with two children in 1997. The AFDC schedule assumes that she has worked while on welfare for more than twelve months, so that she faces a fixed disregard of \$90 and a 73 percent reduction rate. The Jobs First grant is paid in full when reported earnings are at or below the poverty line (filled circle) and is zero above it (open circle). Food stamps and taxes are not included. Computed from the policy parameters in the replication files of \citet{kline/tartari:16}.
\end{minipage}
\end{figure}

Figure~\ref{fig:jf-grants} compares the monthly cash grants under Aid to Families with Dependent Children (AFDC) and Jobs First as a function of earnings reported to the welfare office. Following \citet[Section~I]{kline/tartari:16}, we consider a woman with two children in 1997. AFDC reduces the grant gradually as reported earnings rise, while Jobs First pays the full grant up to the poverty line and nothing above it. If she reports her earnings truthfully, reducing her monthly earnings from \$1,200 to \$1,111 costs her \$89 in earnings and makes her eligible for the full Jobs First grant of about \$543. Jobs First also introduced a 21-month time limit and stricter work requirements, but no woman could reach the time limit during the seven quarters following random assignment \citep[Section~II.C]{kline/tartari:16}.

Between January 1996 and February 1997, MDRC, a nonprofit social policy research organization, randomly assigned the 4,803 single parents in the evaluation sample, including both welfare applicants and recipients, to either AFDC or Jobs First. The public-use files combine a baseline survey with administrative records of monthly welfare receipt and of quarterly earnings covered by unemployment insurance. Earnings reported to the welfare office are not observed. KT's analysis sample contains 4,642 of these women. Following KT, we compare quarterly earnings with three times the monthly poverty line for an assistance unit one person larger than the size inferred at baseline, rounded to the nearest \$100 \citep[Section~II.A and footnote~8]{kline/tartari:16}. This cutoff is a proxy for monthly eligibility.

The data form a panel: we observe each woman for seven quarters after random assignment, and KT pool these quarters. Our framework requires two independent samples of i.i.d.\ observations. For simplicity, we use a single quarter for every woman, the last of the seven. In Appendix~\ref{sec:app-mixed} we discuss how the seven quarters could be accomodated at the expense of additional notation. 

KT discard \emph{mixed} quarters, in which a woman receives welfare in only one or two months, since one cannot tell whether she earned above the line in the months she received it \citep[footnote~24]{kline/tartari:16}. We follow them and drop the women whose last quarter is mixed. Comparing the retained women in the two groups as responses of a common population then requires an assumption on this selection, and we maintain that a woman's last quarter would be mixed under both policies or under neither. The similar fractions of mixed quarters in the two groups that KT report cannot establish this. Appendix~\ref{sec:app-mixed} explores what can be learned without this assumption by retaining mixed quarters.

We assume that the women are i.i.d.\ and that the vector of policy assignments is independent of their potential outcomes under the two policies. Given the assignments and which women are retained, the AFDC and Jobs First observations are then two independent samples, each i.i.d.\ from the distribution of the states of retained women under the corresponding policy.

\subsection{Compatibility and Revealed Preference}\label{sec:app-compatibility}

We classify the last quarter of each retained woman by her administrative quarterly earnings, which are zero ($0$), positive and at or below the cutoff ($1$), or above it ($2$), and by whether she receives welfare in none of its months ($n$) or in all of them ($p$). Let $X$ and $Y$ denote the states a retained woman would occupy under AFDC and under Jobs First, in $\mathcal S=\{0n,1n,2n,0p,1p,2p\}$, and let $P_X$ and $P_Y$ denote their distributions. The experiment reveals $P_X$ and $P_Y$, but not the joint distribution of $(X,Y)$. We test
\begin{equation}\label{eq:H0-kt}
H_0^{\rm KT}:\ P_X\text{ and }P_Y\text{ can be rationalized by KT's baseline revealed preference model}~.
\end{equation}

In KT's model, a woman chooses a job offer, whether to receive welfare, and how much of her earnings to report to the welfare office. Her preferences and offers are unrestricted across women but the same under both policies, apart from the changes that describe the reform \citep[Sections~IV and~V]{kline/tartari:16}. Compare, for given earnings and participation, the best reporting option under each policy. Options off welfare are unchanged. With positive earnings at or below the line, a woman on welfare obtains the full Jobs First grant by reporting truthfully, so $1p$ can only improve. Receiving welfare without working, $0p$, can only worsen, because of the work requirements. With earnings above the line, a woman on welfare is underreporting, and under KT's simplification \citep[Section~VI.A]{kline/tartari:16}, an optimal underreport yields the same grant at the same concealment cost under either policy, so $2p$ is unchanged.

Consider a woman in $2n$ under AFDC, who earned above the line without welfare. The option she chose is unchanged under Jobs First, and every other option outside $1p$ is unchanged or worse, so none of them can attract her (KT assume that ties are broken in the same way under both policies; their footnote~16). Only an option in $1p$ can attract her, in which case she earns at most the line and takes up welfare. She therefore stays in $2n$ or opts in. By the same reasoning, a woman in $0n$, $1n$, or $2p$ stays or moves to $1p$, a woman in $1p$ stays, and a woman in $0p$ may move to any state \citep[Table~3]{kline/tartari:16}. Staying in a state need not mean keeping the same earnings.

Hence no woman can leave the pair of states $\{2n,1p\}$, and the combined share of $2n$ and $1p$ cannot fall when the policy changes: any decline in the share in $2n$ must be matched by at least as large an increase in the share in $1p$. The same argument applies to $1p$ together with any subset $H$ of the middle states $0n$, $1n$, $2n$, and $2p$, and gives the 16 inequalities
\begin{equation}\label{eq:jf-ineq}
P_X(\{1p\}\cup H)\le P_Y(\{1p\}\cup H)~,\qquad H\subseteq\{0n,1n,2n,2p\}~.
\end{equation}
KT show that these inequalities exhaust what their model implies for $P_X$ and $P_Y$ \citep[Section~VII.F]{kline/tartari:16}.

Our observation is that $H_0^{\rm KT}$ is a compatibility hypothesis. Collect the allowed moves in
\begin{equation}\label{eq:jf-gamma}
\Gamma(0p)=\mathcal S~,\qquad\Gamma(s)=\{s,1p\}\ \text{ for }s\in\{0n,1n,2n,2p\}~,\qquad\Gamma(1p)=\{1p\}~.
\end{equation}
A compatible joint distribution puts all its mass on allowed pairs, so the argument above shows that compatibility implies \eqref{eq:jf-ineq}. Conversely, suppose that \eqref{eq:jf-ineq} holds, and let $H$ consist of those middle states for which the AFDC share exceeds the Jobs First share. Keep the AFDC mass in $1p$ there, keep the smaller of the two shares at each middle state, and send the excess in each state of $H$ to $1p$; the inequality for $\{1p\}\cup H$ states that $1p$ has room for these arrivals. The remaining AFDC mass is in $0p$, which may move to any state, so it fills the remaining Jobs First shares, and the result is a compatible joint distribution. Hence
\[
H_0^{\rm KT}\quad\Longleftrightarrow\quad\eqref{eq:jf-ineq}\text{ holds}\quad\Longleftrightarrow\quad P_X\text{ and }P_Y\text{ are compatible, as in \eqref{eq:P0}, under }\eqref{eq:jf-gamma}~,
\]
which completes Step~1.

For Step~2, we subtract the Jobs First sample share in each set $U=\{1p\}\cup H$ from the AFDC sample share, and take the largest of the 16 differences $\hat P_{X,a}(U)-\hat P_{Y,a}(U)$ and zero. Since each $U$ satisfies $\Gamma(U)=U$, this is the statistic in \eqref{eq:upper-stat} for the family formed by these sets and the empty set.

For Step~3, since $\Gamma(U)=U$, we can permute the observed states. We reassign them between the two groups at random, keeping the group sizes fixed, compute $p_B$ as in Algorithm~\ref{alg:pB}, and reject $H_0^{\rm KT}$ when $p_B\le\alpha$, which controls size by Corollary~\ref{cor:rows}. KT report that their adjusted estimates, which pool the seven quarters, satisfy all 16 restrictions.

\subsection{Empirical Results}\label{sec:app-results}

We are currently awaiting approval to access the microdata from Connecticut's Jobs First experiment. We will report the result of the joint test in a subsequent version of the paper.

\section{Power}\label{sec:power}

In this section we discuss the power of the test in Corollary~\ref{cor:rows}. One might be concerned that a test that controls size in finite samples under such weak assumptions on the data has only trivial power. We address this concern with two lower bounds on power. The first follows from Hoeffding's inequality and has a short proof, but it can be loose for alternatives close to the null. Lemma~\ref{lem:power} in the supplemental appendix gives a sharper bound based on binomial probabilities, and Table~\ref{tab:power} illustrates both. Optimality and uniform rankings of tests by power are beyond the scope of this paper.

We work in the setting of Corollary~\ref{cor:rows} and abbreviate the $p$-value $p(a_0,v(W))$ by $p$. Let $\Delta=\delta_\C(P_X,P_Y)$ denote the largest population violation in \eqref{eq:restricted}, and let $m=n_xn_y/n$. The bound uses a deterministic cutoff $c_\alpha=c_\alpha(n_x,n_y)$ such that, for every pooled sample $w$, at most a fraction $\alpha$ of the assignments $a\in\A$ give $T(a,v(w))>c_\alpha$, with $T$ as in \eqref{eq:row-stat}. If the observed statistic exceeds $c_\alpha$, every assignment counted in \eqref{eq:pvalue} also gives a statistic strictly above $c_\alpha$, so $p\le\alpha$ and the test rejects, with or without ties. The cutoff serves only to bound power; the test is computed exactly as before. Then
\begin{equation}\label{eq:power}
P\{p\le\alpha\}\ge1-\exp\{-2m(\Delta-c_\alpha)^2\}\qquad\text{whenever }\Delta>c_\alpha~.
\end{equation}

To see this, take $C\in\C$ with $d_C=P_X(C)-P_Y(\Gamma(C))>c_\alpha$. If $D_C(a_0,v(W))>c_\alpha$, the observed statistic exceeds $c_\alpha$ and the test rejects, so
\[
P\{p>\alpha\}\le P\{D_C(a_0,v(W))\le c_\alpha\}\le\exp\{-2m(d_C-c_\alpha)^2\}~.
\]
The second inequality is Hoeffding's inequality. The difference $D_C(a_0,v(W))$ has mean $d_C$ and is a weighted sum of $n$ independent indicators, with weight $1/n_x$ on each indicator in the $X$ sample and $-1/n_y$ on each indicator in the $Y$ sample, so the squared ranges of the terms sum to $1/n_x+1/n_y=1/m$. The supremum in \eqref{eq:restricted} need not be attained, but letting $d_C$ approach $\Delta$ gives \eqref{eq:power}. In particular, if
\begin{equation}\label{eq:power-threshold}
d>c_\alpha+\sqrt{\frac{\log(1/(1-\alpha))}{2m}}~,
\end{equation}
the right side of \eqref{eq:power} exceeds $\alpha$ for every distribution with $\Delta\ge d$, so power is uniformly above the nominal level against these alternatives.

\begin{table}[t]
\centering
\caption{Lower bounds on power at the 5\% level}\label{tab:power}
\begin{tabular*}{\linewidth}{@{\extracolsep{\fill}}lrcccc@{}}
\toprule
&&&\multicolumn{3}{c}{Minimum violation $d$}\\
\cmidrule(l){4-6}
Test & $n_x=n_y$ & $c_{.05}$ & 0.10 & 0.15 & 0.20\\
\midrule
Dominance & 100 & 0.170 & 0.000 (0.009) & 0.000 (0.229) & 0.086 (0.636)\\
 & 250 & 0.108 & 0.000 (0.275) & 0.356 (0.811) & 0.879 (0.978)\\
 & 500 & 0.076 & 0.250 (0.757) & 0.935 (0.989) & 0.999 (0.999)\\
\addlinespace
Instrument validity & 100 & 0.240 & 0.000 (0.000) & 0.000 (0.005) & 0.000 (0.127)\\
 & 250 & 0.152 & 0.000 (0.003) & 0.000 (0.405) & 0.437 (0.847)\\
 & 500 & 0.108 & 0.000 (0.226) & 0.586 (0.899) & 0.985 (0.998)\\
\addlinespace
Jobs First & 100 & 0.200 & 0.000 (0.000) & 0.000 (0.063) & 0.000 (0.431)\\
 & 250 & 0.124 & 0.000 (0.081) & 0.155 (0.699) & 0.764 (0.951)\\
 & 500 & 0.088 & 0.069 (0.625) & 0.853 (0.972) & 0.998 (0.999)\\
\bottomrule
\end{tabular*}
\begin{minipage}{\linewidth}\footnotesize\smallskip
Notes: For every distribution with $\Delta\ge d$, each entry gives the lower bound in \eqref{eq:power}, set to zero when $d\le c_{.05}$, and, in parentheses, a conservative numerical lower bound on the minimum in Lemma~\ref{lem:power}, computed as in Appendix~\ref{supp:binomial}. All entries are rounded down. Dominance is the one-sided KS test of Example~\ref{ex:sd}, instrument validity uses the unweighted statistic in \eqref{eq:iv-stat}, and Jobs First tests the 16 inequalities of Section~\ref{sec:app-compatibility} jointly. Appendix~\ref{supp:cutoffs} describes the cutoffs $c_{.05}$.
\end{minipage}
\end{table}

Table~\ref{tab:power} reports both bounds at the 5\% level for the three applications, with the cutoffs described in Appendix~\ref{supp:cutoffs}. Each entry holds for every distribution with $\Delta\ge d$ at the stated sample sizes; these are guarantees, not rejection frequencies at particular distributions as in Section~\ref{sec:iv-sim}. For each test, the table exhibits alternatives against which power is uniformly above the nominal level. Both bounds improve substantially from 100 to 500 observations per group, and the binomial bound often guarantees nontrivial power where \eqref{eq:power} gives zero.

Finally, \eqref{eq:power} implies that power tends to one whenever $\sqrt m(\Delta-c_\alpha)\to\infty$; having $\Delta>c_\alpha$ at each sample size need not suffice. For the three applications in Table~\ref{tab:power}, $c_\alpha\to0$ as $m\to\infty$ (Appendix~\ref{supp:cutoffs}). Since the bound in Lemma~\ref{lem:power} at $d=\Delta$ is at least the one in \eqref{eq:power}, both bounds tend to one against every fixed alternative with $\Delta>0$, with no condition on the relative sample sizes.

\appendices

\renewcommand{\theequation}{\Alph{section}-\arabic{equation}}
\setcounter{equation}{0}

\section{Proofs of the Main Results}\label{app:proofs}

\subsection{Proof of Lemma~\ref{lem:fixed}}\label{app:proof-lemma}

Throughout the proof, we fix the compatible pairs and let $M=|\A|$. Thus, the only source of randomness is the assignment.

\noindent\underline{Step 1:} We show that the infeasible test controls size for every $\alpha\in(0,1)$. To this end, order the assignments in $\A$ as $a^{(1)},\dots,a^{(M)}$ with the property that
\begin{equation}\label{eq:fixed0}
T^*(a^{(1)})\geq T^*(a^{(2)})\geq\dots\geq T^*(a^{(M)})~.
\end{equation}
Assignments with the same value of the statistic are ordered arbitrarily. For every $j=1,\dots,M$, we have
\begin{equation}\label{eq:fixed1}
p^*(a^{(j)}) \overset{(1)}{=} \frac{1}{M}\sum_{k=1}^M\ind\{T^*(a^{(k)})\geq T^*(a^{(j)})\} \overset{(2)}{\geq} \frac{j}{M}~,
\end{equation}
where (1) holds by the definition of $p^*$ and (2) by the ordering of the assignments in \eqref{eq:fixed0}, which implies that the first $j$ summands equal one (as may some of the remaining summands in the presence of ties). It follows that
\begin{equation}\label{eq:rank-count}
\frac{1}{M}\sum_{a\in\A}\ind\{p^*(a)\leq\alpha\}
\overset{(1)}{\leq}\frac{1}{M}\sum_{j=1}^M\ind\{j/M\leq\alpha\}
\overset{(2)}{=}\frac{\lfloor\alpha M\rfloor}{M}
\overset{(3)}{\leq}\alpha~,
\end{equation}
where (1) holds by \eqref{eq:fixed1}, (2) by counting the integers $j\in\{1,\dots,M\}$ such that $j\leq\alpha M$, and (3) by the definition of the floor function.

The same argument shows that, for any collection of real numbers $s_1,\dots,s_m$, possibly with ties, at most $\lfloor\alpha m\rfloor$ indices $i$ satisfy $\sum_{j=1}^m\ind\{s_j\geq s_i\}\leq\alpha m$. We use this result in Appendix~\ref{app:proof-algorithm}.

\noindent\underline{Step 2:} We establish the first claim of the lemma. To this end, fix any $a\in\A$ and consider any $\tilde a\in\A$ such that $T^*(\tilde a)\geq T^*(a)$. Then,
\begin{equation*}
T(\tilde a,w(a))\overset{(1)}{\geq}T(\tilde a,w(\tilde a))\overset{(2)}{=}T^*(\tilde a)\overset{(3)}{\geq}T^*(a)\overset{(4)}{=}T(a,w(a))~,
\end{equation*}
where (1) holds by Assumption~\ref{ass:comparison}, (2) and (4) by the definition of $T^*$, and (3) by the choice of $\tilde a$. Thus, for every $\tilde a\in\A$,
\begin{equation*}
\ind\{T(\tilde a,w(a))\geq T(a,w(a))\}\geq\ind\{T^*(\tilde a)\geq T^*(a)\}~.
\end{equation*}
Averaging both sides over $\tilde a\in\A$ yields $p(a,w(a))\geq p^*(a)$, as desired.

\noindent\underline{Step 3:} We establish the second claim of the lemma. For every $\alpha\in(0,1)$, we have
\begin{equation*}
\frac{1}{M}\sum_{a\in\A}\ind\{p(a,w(a))\leq\alpha\}\overset{(1)}{\leq}\frac{1}{M}\sum_{a\in\A}\ind\{p^*(a)\leq\alpha\}\overset{(2)}{\leq}\alpha~,
\end{equation*}
where (1) holds by Step~2 and (2) by \eqref{eq:rank-count} in Step~1. Note that the argument uses neither a sampling model for the pairs nor random tie-breaking.

\subsection{Proof of Theorem~\ref{thm:main} for full enumeration}\label{app:proof-theorem}

Fix $P\in\mathbf P_0$ and choose $Q\in\Q(P_X,P_Y)$ with $Q\{Y\in\Gamma(X)\}=1$. Write $\mathbb P_Q$ and $\mathbb E_Q$ for probability and expectation in the artificial experiment of Section~\ref{sec:main-result}. Recall that, in this experiment,
\[
 V=((X_i^\circ,Y_i^\circ):1\le i\le n)\sim Q^{\otimes n},
 \qquad A\sim\operatorname{Unif}(\A)~,
\]
independently. For $a\in\A$, let $W(a)$ have entries $W_i(a)=(1-a_i)X_i^\circ+a_iY_i^\circ$. Both $W(a)$ and $p(a,W(a))$ are Borel functions of $V$ by construction and Assumption~\ref{ass:invariance}. 

\noindent\underline{Step 1:} We establish \eqref{eq:same-law}. By the law of iterated expectations and the independence of $V$ and $A$, it suffices to show that, for every $a\in\A$ and $u\in[0,1]$,
\begin{equation}\label{eq:proof-theorem1}
\mathbb P_Q\{p(a,W(a))\leq u\}=P\{p(a_0,W)\leq u\}~.
\end{equation}

Fix any $a\in\A$ for the remainder of this step and choose a permutation $\pi\in\Pi$ such that $a^\pi=a_0$. First, observe that
\begin{equation*}
W(a)^\pi=\big(
\underbrace{X^\circ_{\pi(1)},\dots,X^\circ_{\pi(n_x)}}_{n_x\text{ draws from }P_X},
\underbrace{Y^\circ_{\pi(n_x+1)},\dots,Y^\circ_{\pi(n)}}_{n_y\text{ draws from }P_Y}
\big)~.
\end{equation*}
Since each entry comes from a different pair and the pairs are i.i.d.\ with distribution $Q$, these entries are independent with the indicated marginal distributions. Thus, the distribution of $W(a)^\pi$ under $\mathbb P_Q$ coincides with that of $W$ under $P$.

Next, we show that reordering both arguments of $p(a,w)$ by $\pi$ leaves its value unchanged. Indeed, for every $w$,
\begin{equation}\label{eq:proof-theorem2}
p(a^\pi,w^\pi)
\overset{(1)}{=}\frac{1}{|\A|}\sum_{b\in\A}\ind\{T(b^\pi,w^\pi)\geq T(a^\pi,w^\pi)\}
\overset{(2)}{=}\frac{1}{|\A|}\sum_{b\in\A}\ind\{T(b,w)\geq T(a,w)\}
\overset{(3)}{=}p(a,w)~,
\end{equation}
where (1) holds by the definition of $p$ and the fact that $b\mapsto b^\pi$ is a bijection of $\A$, (2) by Assumption~\ref{ass:invariance}, and (3) by the definition of $p$.

Combining these two observations, we have, for every $u\in[0,1]$,
\begin{equation*}
\begin{aligned}
\mathbb P_Q\{p(a,W(a))\leq u\}
\overset{(1)}{=}\mathbb P_Q\{p(a^\pi,W(a)^\pi)\leq u\}
\overset{(2)}{=}\mathbb P_Q\{p(a_0,W(a)^\pi)\leq u\}
\overset{(3)}{=}P\{p(a_0,W)\leq u\}~,
\end{aligned}
\end{equation*}
as desired in \eqref{eq:proof-theorem1}, where (1) holds by \eqref{eq:proof-theorem2}, (2) by the choice of $\pi$, and (3) by the fact that the distribution of $W(a)^\pi$ under $\mathbb P_Q$ coincides with that of $W$ under $P$.

\noindent\underline{Step 2:} We now condition on the pairs.
Given $V$, the assignment $A$ remains uniform on $\A$. Hence
\[
 \mathbb P_Q\{p(A,W(A))\le\alpha\mid V\}
 =\frac1{|\A|}\sum_{a\in\A}\ind\{p(a,W(a))\le\alpha\}
 \overset{(1)}{\le}\alpha
\qquad\mathbb P_Q\text{-a.s.}~,
\]
where (1) holds by Lemma~\ref{lem:fixed} and the fact that the pairs are compatible with $\mathbb P_Q$-probability one.

\noindent\underline{Step 3:} We establish \eqref{eq:main} by combining our previous steps. For every $\alpha\in(0,1)$, we have
\begin{align*}
P\{p(a_0,W)\leq\alpha\}
\overset{(1)}{=}\mathbb P_Q\{p(A,W(A))\leq\alpha\}
\overset{(2)}{=}\mathbb E_Q\big[\mathbb P_Q\{p(A,W(A))\leq\alpha\mid V\}\big]
\overset{(3)}{\leq}\alpha~,
\end{align*}
where (1) holds by step 1, (2) by the law of iterated expectations, and (3) by step 2. Since $P\in\mathbf P_0$ was arbitrary, this proves \eqref{eq:main}. Appendix~\ref{app:proof-algorithm} treats Algorithm~\ref{alg:pB}.

\subsection{Proof of the result for stochastic dominance}\label{app:proof-ks}

It suffices to show that the KS statistic in \eqref{eq:ks} satisfies Assumptions~\ref{ass:invariance} and~\ref{ass:comparison}. Since \eqref{eq:sd} is equivalent to compatibility for $\Gamma(x)=[x,\infty)$ (Example~\ref{ex:sd}), Theorem~\ref{thm:main} then gives \eqref{eq:ks-valid} and the corresponding statement for Algorithm~\ref{alg:pB}. Write $\hat F_{X,a}(t;w)$ and $\hat F_{Y,a}(t;w)$ for the empirical c.d.f.s of Section~\ref{sec:test}, now indicating their dependence on $w$.

\noindent\underline{Step 1:} We first verify Assumption~\ref{ass:invariance}. Permuting positions and labels together leaves both empirical c.d.f.s unchanged, so $T(a^\pi,w^\pi)=T(a,w)$. For measurability, note that $\hat F_{Y,a}(\cdot;w)-\hat F_{X,a}(\cdot;w)$ is constant between successive distinct pooled observations and equals zero below the smallest and at the largest. Hence

\[
 T(a,w)=\max_{1\le i\le n}\sum_{j=1}^n\Big(\frac{a_j}{n_y}-\frac{1-a_j}{n_x}\Big)\ind\{w_j\le w_i\}~,
\]
which is Borel in $w$ for fixed $a$, since each indicator is.

\noindent\underline{Step 2:} We now verify Assumption~\ref{ass:comparison}. Fix pairs with $x_i\le y_i$ for every $i$ and $a,\tilde a\in\A$. Since $w_i(a)\in\{x_i,y_i\}$, we have $w_i(a)\ge x_i=w_i(\tilde a)$ if $\tilde a_i=0$ and $w_i(a)\le y_i=w_i(\tilde a)$ if $\tilde a_i=1$. Hence, for every $t\in\R$,
\[
\hat F_{X,\tilde a}(t;w(a))\le\hat F_{X,\tilde a}(t;w(\tilde a))
\qquad\text{and}\qquad
\hat F_{Y,\tilde a}(t;w(a))\ge\hat F_{Y,\tilde a}(t;w(\tilde a))~.
\]
Subtracting the first inequality from the second and taking the supremum over $t$ gives $T(\tilde a,w(a))\ge T(\tilde a,w(\tilde a))$. The inequalities are weak, so ties within or across groups require no separate treatment.

\subsection{Proof of Corollary~\ref{cor:rows}}\label{app:proof-corollary}

\noindent\underline{Step 1:} We first express the row statistic as a statistic of observations in $\R^{k+1}$. Let $\tilde X_i=(0,X_i)$ and $\tilde Y_j=(1,Y_j)$. The first coordinate records the sample of origin and stays with the observation under reassignment. Together, the two coordinates determine every entry in \eqref{eq:rows}. For each $C\in\C$, the entry in column $C$ is given by
\[
 h_C(\ell,z)=
 \begin{cases}
 \ind\{z\in C\}&\text{if }\ell=0~,\\
 \ind\{z\in\Gamma(C)\}&\text{if }\ell=1~.
 \end{cases}
\]
The augmented samples still satisfy the sampling assumptions, now in $\R^{k+1}$. Define $\tilde\Gamma$ by declaring $((0,x),(1,y))$ compatible whenever $y\in\Gamma(x)$ and all other pairs incompatible. This graph is Borel, since it is the intersection of the sets on which the two labels equal zero and one with the inverse image of the graph of $\Gamma$ under the projection that drops the labels. Any compatible coupling of $X$ and $Y$ induces one of $(0,X)$ and $(1,Y)$.

For $\tilde w=((\ell_i,z_i):1\le i\le n)$ with $\ell\in\A$, define
\[
\tilde T(a,\tilde w)=\sup_{C\in\C}\Big\{\frac1{n_x}\sum_{i=1}^n(1-a_i)h_C(\ell_i,z_i)
 -\frac1{n_y}\sum_{i=1}^na_i h_C(\ell_i,z_i)\Big\}~.
\]
Set $\tilde T=0$ elsewhere. Here $\ell_i$ determines the indicator and $a_i$ determines which average includes it. On the augmented data $\tilde W=(\tilde X_1,\dots,\tilde X_{n_x},\tilde Y_1,\dots,\tilde Y_{n_y})$, we have $\tilde T(a,\tilde W)=T(a,v(W))$ for every $a$. Thus the two procedures agree for full enumeration and for any draws in Algorithm~\ref{alg:pB}.

\noindent\underline{Step 2:} We next verify Assumption~\ref{ass:invariance}.
Permuting the augmented observations and their assignments together simply reindexes the sums and preserves the condition $\ell\in\A$. For measurability, fix $\ell\in\A$ and choose $\sigma$ with $\ell^\sigma=a_0$. Writing $z=(z_1,\dots,z_n)$, we have
\[
\tilde T(a,\tilde w)=\tilde T(a^\sigma,\tilde w^\sigma)=T(a^\sigma,v(z^\sigma))~.
\]
This is a Borel function of $z$, because $w\mapsto T(a^\sigma,v(w))$ is Borel by assumption and $z\mapsto z^\sigma$ is continuous. There are finitely many such $\ell$, and the statistic is zero elsewhere.

\noindent\underline{Step 3:} We now verify Assumption~\ref{ass:comparison}. Fix compatible augmented pairs $((0,x_i),(1,y_i))$ and two assignments $a,\tilde a$. Write $v(a)$ for the rows revealed by $a$. Holding fixed the $X$ and $Y$ groups formed by $\tilde a$, we compare the statistic computed from $v(a)$ with the one computed from $v(\tilde a)$.

Fix a column $C\in\C$. Since $y_i\in\Gamma(x_i)$, \eqref{eq:pointwise} gives
\[
 h_C(0,x_i)=\ind\{x_i\in C\}\le\ind\{y_i\in\Gamma(C)\}=h_C(1,y_i)~.
\]
When $\tilde a$ reveals the data, each pair in the $X$ group supplies its smaller entry and each pair in the $Y$ group supplies its larger entry. Using $a$ to reveal the data can therefore only raise the $X$ average and lower the $Y$ average. Since $D_C$ subtracts the $Y$ average from the $X$ average and $C$ was arbitrary,
\[
 D_C(\tilde a,v(a))\ge D_C(\tilde a,v(\tilde a))\qquad\text{for every }C\in\C~.
\]
Taking the supremum over $C$ on both sides gives Assumption~\ref{ass:comparison}. Theorem~\ref{thm:main} now applies.

\subsection{Proof of Corollary~\ref{cor:iv}}\label{app:proof-iv}

Fix $\mathbf Z=\mathbf z$. If all instruments are equal, both $p$-values are one. Otherwise, Section~\ref{sec:iv-null} gives two independent i.i.d.\ samples with compatible distributions under $H_0^{\rm IV}$. The main question is why recomputing the denominator in \eqref{eq:iv-weighted} under every assignment preserves Assumption~\ref{ass:comparison}.

\noindent\underline{Step 1:} We first express both contrasts in terms of upper sets.
For an interval $J$, take $U=B_1(J)$ for the treated contrast and $U=B_0(J)^c$ for the untreated contrast. Both are upper sets. Taking complements reverses the difference in shares and leaves each variance term unchanged. Thus, writing $u=\hat P_{X,a}(U)$ and $v=\hat P_{Y,a}(U)$, the contributions to the unweighted and weighted statistics are, respectively
\[
 u-v
 \qquad\text{and}\qquad
 g(u,v)=\frac{u-v}{\max\{\xi,V(u,v)^{1/2}\}}~,
 \qquad
 V(u,v)=\frac{n_y}{n}u(1-u)+\frac{n_x}{n}v(1-v)~.
\]

\noindent\underline{Step 2:} We now verify Assumption~\ref{ass:comparison}.
Fix compatible pairs and group the observations according to $\tilde a$. For every upper set $U$,
\[
 \ind\{x_i\in U\}\le\ind\{w_i(a)\in U\}\le\ind\{y_i\in U\}~.
\]
As in Appendix~\ref{app:proof-corollary}, replacing $w(\tilde a)$ by $w(a)$ can only raise $u$ and lower $v$. This proves the comparison for $u-v$. For the weighted statistic it suffices to show that $g$ is nondecreasing in $u$ and nonincreasing in $v$.

Where $V\le\xi^2$, the denominator is fixed at $\xi$, so $g(u,v)=(u-v)/\xi$ is increasing in $u$ and decreasing in $v$. Where $V>\xi^2$, the denominator also changes with the shares. Write $b=n_y/n$, so that $V=bu(1-u)+(1-b)v(1-v)$. Holding $v$ fixed and differentiating $g(u,v)=(u-v)V^{-1/2}$ gives
\[
\partial_u g=\frac{1}{\sqrt V}-\frac{(u-v)b(1-2u)}{2V^{3/2}}~.
\]
Multiplying by $2V^{3/2}>0$ preserves the sign of $\partial_u g$. Let $H=u(1-v)+v(1-u)$, which is nonnegative for $u,v\in[0,1]$. In $2V^{3/2}\partial_u g$, the terms proportional to $b$ simplify using $2u(1-u)-(u-v)(1-2u)=H$. In $-2V^{3/2}\partial_v g$, the terms proportional to $1-b$ simplify using $2v(1-v)+(u-v)(1-2v)=H$. Hence
\begin{align*}
 2V^{3/2}\,\partial_u g &= 2V-b(u-v)(1-2u)=bH+2(1-b)v(1-v)\ge0~,\\
 -2V^{3/2}\,\partial_v g &= 2V+(1-b)(u-v)(1-2v)=(1-b)H+2bu(1-u)\ge0~.
\end{align*}
Thus increasing $u$ or decreasing $v$ can only raise $g$ wherever $V>\xi^2$.

It remains to consider changes in the shares that cross $V=\xi^2$. Fix $v$ and let $u$ vary from zero to one. Since $V$ is quadratic in $u$, the denominator can switch between $\xi$ and $\sqrt V$ at most twice. On each resulting interval $g$ is nondecreasing in $u$, and at each switch the two formulas agree because $\sqrt V=\xi>0$. Hence $g$ is nondecreasing in $u$ on the whole interval. The same reasoning with $u$ fixed shows that $g$ is nonincreasing in $v$. The reassignment comparison above therefore weakly raises the weighted contrast for every set. Taking suprema and the maximum with zero preserves the inequality.

\noindent\underline{Step 3:} To apply Theorem~\ref{thm:main}, it remains to verify Assumption~\ref{ass:invariance}.
Reordering observations and labels together preserves all shares. On any finite sample, every interval selects the same observations of a given treatment status as some open interval with rational endpoints. We can place its endpoints between distinct outcomes or beyond the extremes, including when the selection is empty. Both suprema can therefore be taken over a fixed countable family of Borel functions and are measurable.

Choose $\pi$ with $\mathbf z^\pi=a_0$. As in Appendix~\ref{app:proof-theorem}, $p(\mathbf z,w)=p(a_0,w^\pi)$. Applying $\pi$ also to each simulated assignment preserves every comparison and the joint law of the draws given the data and instruments. Theorem~\ref{thm:main} applied to $W^\pi$ gives both conditional bounds. Averaging over $\mathbf Z$ gives the unconditional bounds.

\bibliography{compatibility}

\clearpage
\hypersetup{pageanchor=false}
\begin{titlepage}
  \centering

  {\Large \textsc{Supplemental Appendix for}\\[0.5em]
  \textbf{``Permutation Tests for Compatibility''}}\\[2em]

  {\large
  \begin{minipage}[t]{0.45\textwidth}
    \centering
    Federico A. Bugni\\
    Department of Economics\\
    Northwestern University\\
    \url{federico.bugni@northwestern.edu}
  \end{minipage}
  \hfill
  \begin{minipage}[t]{0.45\textwidth}
    \centering
    Ivan A.\ Canay\\
    Department of Economics\\
    Northwestern University\\
    \url{iacanay@northwestern.edu}
  \end{minipage}

  \par\vspace{1.5em}

  \begin{minipage}[t]{\textwidth}
    \centering
    Deborah Kim\\
    Department of Economics\\
    University of Warwick\\
    \url{deborah.kim@warwick.ac.uk}
  \end{minipage}
  \par
  }
  \vspace{3em}
  \today

  \begin{spacing}{1.1}
  \begin{abstract}
  \noindent
  This document provides supplemental material for the paper ``Permutation Tests for Compatibility.'' It contains the proof of Theorem~\ref{thm:main} for Algorithm~\ref{alg:pB}, an example on studentization for Remark~\ref{rem:studentize}, the general optimal transport formulation with the application to entry games, the derivations behind the power bounds in Section~\ref{sec:power}, and an extension of the empirical application in Section~\ref{sec:application} that keeps mixed quarters.
  \end{abstract}
  \end{spacing}

  \vspace{1em}
  \noindent\textbf{KEYWORDS:} permutation tests, stochastic dominance, instrument validity, optimal transport.

  \vspace{0.5em}
  \noindent\textbf{JEL codes:} C12, C14.

  \vfill
\end{titlepage}
\setcounter{page}{1}
\setcounter{section}{0}
\setcounter{equation}{0}
\setcounter{lemma}{0}
\renewcommand{\thesection}{S.\arabic{section}}
\renewcommand{\theHsection}{supp.\arabic{section}}
\renewcommand{\theequation}{S.\arabic{section}-\arabic{equation}}
\renewcommand{\theHequation}{supp.\arabic{section}.\arabic{equation}}
\renewcommand{\thelemma}{S.\arabic{lemma}}
\renewcommand{\theHlemma}{supp.\arabic{lemma}}
\setcounter{proposition}{0}
\renewcommand{\theproposition}{S.\arabic{proposition}}
\renewcommand{\theHproposition}{supp.\arabic{proposition}}

\section{Proof of Theorem~\ref{thm:main} for Algorithm~\ref{alg:pB}}\label{app:proof-algorithm}

Fix any $P\in\mathbf P_0$ and $B\geq1$. Consider the artificial experiment of Appendix~\ref{app:proof-theorem} and let $A_0=A$ denote the assignment that reveals the observations. Let $A_1,\dots,A_B$ be i.i.d.\ uniform draws from $\A$, independent of $(A,V)$. We continue to use $\mathbb P_Q$ and $\mathbb E_Q$ to denote probability and expectation in this enlarged artificial experiment. Similarly, $P$ incorporates the randomness of the simulated assignments in the original experiment. Recall that, for any $a\in\A$ and $w$, Algorithm~\ref{alg:pB} computes
\begin{equation}\label{eq:pB_1}
p_B(a,w)=\frac{1+K(a,w)}{B+1}
\qquad\text{where}\qquad
K(a,w)=\sum_{j=1}^B I\{T(A_j,w)\geq T(a,w)\}~.
\end{equation}

\noindent\underline{Step 1:} We show that the permutation test based on Algorithm~\ref{alg:pB} controls size in the artificial experiment conditional on pairs in $V$. To this end, for every $i=0,\dots,B$, define
\begin{equation*}
S_i=T(A_i,W(A_i))
\qquad\text{and}\qquad
R_i=\frac{1}{B+1}\sum_{j=0}^B I\{S_j\geq S_i\}~.
\end{equation*}
Thus, $S_i$ is the statistic obtained when assignment $A_i$ is used to both reveal and group the observations. In particular, $R_0$ is the Monte Carlo analogue of the infeasible $p$-value $p^*(A)$ in Appendix~\ref{app:proof-lemma}. (It is infeasible for the same reason as before. Computing $S_i$ for $i=1,\dots,B$ requires the observations $W(A_i)$ that would have been revealed under assignment $A_i$, whereas only $W(A_0)$ is observed.)

We first show that the infeasible test controls size conditional on $V$. Fix any $\alpha\in(0,1)$. Applying the counting argument at the end of Step~1 of Appendix~\ref{app:proof-lemma} with $m=B+1$ and $(s_1,\dots,s_m)=(S_0,\dots,S_B)$ yields
\begin{equation}\label{eq:rank-count-B}
\frac{1}{B+1}\sum_{i=0}^B I\{R_i\leq\alpha\}
\leq\frac{\lfloor\alpha(B+1)\rfloor}{B+1}\leq\alpha~.
\end{equation}

Since $A_0,\dots,A_B$ are i.i.d.\ and independent of $V$, the random variables $S_0,\dots,S_B$ are conditionally i.i.d.\ given $V$. In particular, exchanging $S_0$ and $S_i$ leaves the conditional joint distribution of $(S_0,\dots,S_B)$ unchanged and exchanges the values of $R_0$ and $R_i$. It follows that $R_0,\dots,R_B$ are identically distributed conditional on $V$. Consequently,
\begin{equation}\label{eq:infeasible-B}
\mathbb P_Q\{R_0\leq\alpha\mid V\}
\overset{(1)}{=}\frac{1}{B+1}\sum_{i=0}^B\mathbb P_Q\{R_i\leq\alpha\mid V\}
=\mathbb E_Q\left[\frac{1}{B+1}\sum_{i=0}^B I\{R_i\leq\alpha\}\,\bigg|\,V\right]
\overset{(2)}{\leq}\alpha
\quad\mathbb P_Q\text{-a.s.}~,
\end{equation}
where (1) holds because $R_0,\dots,R_B$ are identically distributed conditional on $V$, and (2) by \eqref{eq:rank-count-B}.

Next, we show that the feasible $p$-value is weakly larger than its infeasible counterpart. Since the pairs are compatible with $\mathbb P_Q$-probability one, Assumption~\ref{ass:comparison} implies that, for every $j=1,\dots,B$,
\begin{equation*}
T(A_j,W(A_0))\geq T(A_j,W(A_j))=S_j
\qquad\mathbb P_Q\text{-a.s.}~.
\end{equation*}
It follows that
\begin{equation}\label{eq:infeasible-B_2}
p_B(A,W(A))
\overset{(1)}{=}\frac{1+\sum_{j=1}^B I\{T(A_j,W(A_0))\geq S_0\}}{B+1}\overset{(2)}{\geq}\frac{1+\sum_{j=1}^B I\{S_j\geq S_0\}}{B+1}
\overset{(3)}{=}R_0
\qquad\mathbb P_Q\text{-a.s.}~,
\end{equation}
where (1) holds by \eqref{eq:pB_1}, the definition of $S_0$, and the fact that $A_0=A$, (2) by the preceding inequality, and (3) by the definition of $R_0$ and the fact that $I\{S_0\geq S_0\}=1$.

Combining \eqref{eq:infeasible-B} and \eqref{eq:infeasible-B_2}, we obtain
\begin{equation*}
\mathbb P_Q\{p_B(A,W(A))\leq\alpha\mid V\}
\overset{(1)}{\leq}\mathbb P_Q\{R_0\leq\alpha\mid V\}
\overset{(2)}{\leq}\alpha
\qquad\mathbb P_Q\text{-a.s.}~,
\end{equation*}
where (1) holds by \eqref{eq:infeasible-B_2} and (2) by \eqref{eq:infeasible-B}. This concludes the step.

\noindent\underline{Step 2:} We establish the analogue of \eqref{eq:same-law} for Algorithm~\ref{alg:pB}. In particular, we show that, for every $u\in[0,1]$,
\begin{equation}\label{eq:same-law-B}
\mathbb P_Q\{p_B(A,W(A))\leq u\}=P\{p_B(a_0,W)\leq u\}~.
\end{equation}
By \eqref{eq:pB_1}, it suffices to show that $K(A,W(A))$ under $\mathbb P_Q$ and $K(a_0,W)$ under $P$ have the same distribution. 

To this end, fix any $a\in\A$ and $w$. By the definition of $p(a,w)$ and the uniform distribution of $A_1,\dots,A_B$ on $\A$, each summand in $K(a,w)$ is a Bernoulli random variable with success probability $p(a,w)$. Moreover, since $A_1,\dots,A_B$ are independent, $K(a,w)$ has a binomial distribution with parameters $B$ and $p(a,w)$.

Recall that, in the artificial experiment, $A_1,\dots,A_B$ are independent of $(A,V)$, whereas, in the original experiment, they are independent of $W$. Thus, by the preceding argument, conditional on $(A,V)$, $K(A,W(A))$ has a binomial distribution with parameters $B$ and $p(A,W(A))$ under $\mathbb P_Q$. Similarly, conditional on $W$, $K(a_0,W)$ has a binomial distribution with parameters $B$ and $p(a_0,W)$ under $P$. By \eqref{eq:same-law}, the two success probabilities have the same distribution, which we denote by $F$. It follows that, for every $k=0,\dots,B$,
\begin{equation}\label{eq:pB_2}
\mathbb P_Q\{K(A,W(A))=k\}
\overset{(1)}{=}\int_{[0,1]}\binom{B}{k}u^k(1-u)^{B-k}\,dF(u)
\overset{(2)}{=}P\{K(a_0,W)=k\}~,
\end{equation}
where (1) and (2) hold by the law of iterated expectations, conditioning on $(A,V)$ and $W$, respectively, and the conditional binomial distributions established in the preceding paragraph. This establishes \eqref{eq:same-law-B}.

\noindent\underline{Step 3:} We conclude the proof by combining the preceding two steps. For every $\alpha\in(0,1)$, we have
\begin{equation*}
P\{p_B(a_0,W)\leq\alpha\}
\overset{(1)}{=}\mathbb P_Q\{p_B(A,W(A))\leq\alpha\}\overset{(2)}{=}\mathbb E_Q\big[\mathbb P_Q\{p_B(A,W(A))\leq\alpha\mid V\}\big]
\overset{(3)}{\leq}\alpha~,
\end{equation*}
where (1) holds by Step~2, (2) by the law of iterated expectations, and (3) by Step~1. Since $P\in\mathbf P_0$ and $B\geq1$ were arbitrary, the result follows.

Use the artificial experiment of Appendix~\ref{app:proof-theorem}. Let $A_0=A$ denote the random assignment that reveals the observations. Draw $A_1,\dots,A_B$ independently and uniformly from $\A$, independently of $(A,V)$. Use the same probability notation for this enlarged experiment. For any reference assignment $a$, write
\[
 p_B(a,w)=\frac{1+\sum_{j=1}^B\ind\{T(A_j,w)\ge T(a,w)\}}{B+1}~.
\]

\noindent\underline{Step 1:} We first bound the rejection probability conditional on the pairs.
The observed assignment and the $B$ simulated assignments are independent uniform draws given $V$. If each assignment revealed its own observations, the resulting scores
\[
 S_0=T(A_0,W(A_0)),\quad S_1=T(A_1,W(A_1)),\quad\dots,\quad S_B=T(A_B,W(A_B))
\]
would therefore be i.i.d.\ given $V$. The algorithm uses $W(A_0)$ throughout. This leaves $S_0$ unchanged, and Assumption~\ref{ass:comparison} gives $T(A_j,W(A_0))\ge S_j$ for every $j\ge1$ almost surely. Hence
\[
 p_B(A,W(A))\ge\frac1{B+1}\sum_{j=0}^B\ind\{S_j\ge S_0\}~.
\]
The term for $j=0$ accounts for the one in the numerator of $p_B$.

For each $i=0,\dots,B$, let $R_i$ be the fraction of the $B+1$ scores at least as large as $S_i$. For the observed assignment $A_0=A$, $R_0$ is the Monte Carlo analogue of the infeasible $p$-value $p^*(A)$ in Appendix~\ref{app:proof-lemma}. It is infeasible for the same reason: each simulated assignment is scored using the observations it would have revealed. The preceding display gives $p_B(A,W(A))\ge R_0$. By the counting argument in Step~1 of Appendix~\ref{app:proof-lemma}, at most $\lfloor\alpha(B+1)\rfloor$ indices satisfy $R_i\le\alpha$ for any realized list of scores, including lists with repeated assignments or tied scores. Conditional on $V$, the scores are exchangeable, so $\mathbb P_Q\{R_i\le\alpha\mid V\}$ is the same for every $i$. Thus
\begin{align*}
 \mathbb P_Q\{p_B(A,W(A))\le\alpha\mid V\}
 &\le \mathbb P_Q\{R_0\le\alpha\mid V\} \\
 &= \frac{1}{B+1}\sum_{i=0}^B \mathbb P_Q\{R_i\le\alpha\mid V\} \\
 &= \mathbb E_Q\Bigg[
      \frac{1}{B+1}\sum_{i=0}^B \ind\{R_i\le\alpha\}
      \,\Bigg|\, V\Bigg] \\
 &\le \frac{\lfloor\alpha(B+1)\rfloor}{B+1}
 \le \alpha
\end{align*}
almost surely. Taking expectations over $V$ gives $\mathbb P_Q\{p_B(A,W(A))\le\alpha\}\le\alpha$.

\noindent\underline{Step 2:} We now transfer the bound from the artificial experiment to the sampling experiment. Fix a reference assignment $a$ and observations $w$. By definition, $p(a,w)$ is the fraction of assignments
$b\in\A$ for which $T(b,w)\ge T(a,w)$. A uniformly drawn assignment therefore satisfies this inequality with probability $p(a,w)$. Since the algorithm draws $B$ assignments independently, the number $K(a,w)$ of draws satisfying the inequality has distribution $\operatorname{Bin}(B,p(a,w))$.

By \eqref{eq:same-law}, the full-enumeration $p$-values $p(A,W(A))$ and $p(a_0,W)$ have the same distribution. Denote this distribution by $F$. Averaging the conditional binomial probabilities in each experiment gives, for every $k=0,\dots,B$,
\[
 \mathbb P_Q\{K(A,W(A))=k\}
 = \int_{[0,1]} \binom{B}{k}u^k(1-u)^{B-k}\,dF(u)
 = P\{K(a_0,W)=k\}~.
\]
Since $p_B(a,w)=(1+K(a,w))/(B+1)$, the simulated $p$-values also have the same distribution in the two experiments. Step~1 therefore gives $P\{p_B(a_0,W)\le\alpha\}\le\alpha$ for every $P\in\mathbf P_0$ and every $B\ge1$.

\section{Studentization}\label{supp:welch2}

We illustrate how standardization can compromise the finite-sample validity of the permutation test in the stochastic dominance problem of Example~\ref{ex:sd}. Consider the one-sided Cram\'er--von Mises statistic and its standardized counterpart,
\begin{equation}\label{eq:welch1}
T(a,w)~=~\int_{\R}[\hat F_{Y,a}(t)-\hat F_{X,a}(t)]_+^2\,dt
\qquad\text{and}\qquad
T_{\rm std}(a,w)~=~\frac{T(a,w)}{V(a,w)}~,
\end{equation}
where $[u]_+=\max\{u,0\}$ and
\begin{equation*}
V(a,w)~=~\int_{\R}\left\{\frac{\hat F_{X,a}(t)(1-\hat F_{X,a}(t))}{n_x-1}+\frac{\hat F_{Y,a}(t)(1-\hat F_{Y,a}(t))}{n_y-1}\right\}\,dt~.
\end{equation*}
We set $T_{\rm std}(a,w)=0$ whenever $V(a,w)=0$.

Up to a scaling factor, $T$ is a special case of the class of statistics studied by \citet{linton/song/whang:2010}. Its standardized counterpart divides $T$ by the integrated Welch estimator of the pointwise variance of the difference between the two empirical distribution functions. This standardization is closely related to the distance-based statistics of \cite{rizzo/szekely:2010} and \cite{alekseyenko:2016}. In particular, when $V(a,w)>0$, replacing the positive part in the numerator of $T_{\rm std}$ with the absolute value yields the Welch statistic of \citet[eq.~(27)]{alekseyenko:2016} with pairwise distances $d_{ij}=|w_i-w_j|^{1/2}$. When $n_x=n_y$, the resulting statistic also coincides with the DISCO $F$ statistic of \citet[Section~3.1]{rizzo/szekely:2010} (with exponent $\alpha=1$).

Both statistics in \eqref{eq:welch1} satisfy Assumption~\ref{ass:invariance}. To verify Assumption~\ref{ass:comparison} for $T$, note that, by the same argument used for the KS statistic, replacing $w(\tilde a)$ with $w(a)$ while holding $\tilde a$ fixed weakly increases $\hat F_{Y,\tilde a}(t)-\hat F_{X,\tilde a}(t)$ for every $t\in\R$. By this and the fact that $[u]_+^2$ is a nondecreasing function, the result follows by integration.

We next show that $T_{\rm std}$ can violate Assumption~\ref{ass:comparison}. Throughout the remainder of this section, we consider the following example. Let $n_x=n_y=5$ and suppose that $P_X$ assigns probabilities $1/5$ and $4/5$ to $0$ and $2$, respectively, and that $P_Y$ assigns the same probabilities to $0$ and $3$, respectively. Clearly, $F_Y(t)\leq F_X(t)$ for every $t\in\R$, so the null hypothesis of stochastic dominance in \eqref{eq:sd} holds.

Consider a realization of the artificial experiment in which the first eight pairs equal $(2,3)$ and the last two equal $(0,0)$. Let $\tilde a$ assign observations $\{1,2,3,4,5\}$ to group $X$ and $\{6,7,8,9,10\}$ to group $Y$. Let $a$ assign observations $\{2,3,4,5,6\}$ to group $X$ and $\{1,7,8,9,10\}$ to group $Y$. Thus, $a$ and $\tilde a$ differ only in the assignments of observations 1 and 6. The corresponding vectors of revealed observations are $w(\tilde a)=(2,2,2,2,2,3,3,3,0,0)$ and $w(a)=(3,2,2,2,2,2,3,3,0,0)$. Holding the grouping $\tilde a$ fixed, replacing $w(\tilde a)$ with $w(a)$ increases observation 1 in group $X$ from $2$ to $3$ and decreases observation 6 in group $Y$ from $3$ to $2$. This change leaves the numerator of $T_{\rm std}$ unchanged at $8/25$ but increases its denominator from $9/50$ to $11/50$. Consequently,
\begin{equation*}
T_{\rm std}(\tilde a,w(a))~=~\frac{16}{11}~<~\frac{16}{9}~=~T_{\rm std}(\tilde a,w(\tilde a))~,
\end{equation*}
which violates Assumption~\ref{ass:comparison}.

The failure of Assumption~\ref{ass:comparison} does not, by itself, imply that the permutation test based on $T_{\rm std}$ fails to control size. To show that it does, we compute the exact rejection probabilities of both tests by enumeration under the distributions $P_X$ and $P_Y$ specified above, with $n_x=n_y=5$. At the nominal level of $5\%$, the permutation tests based on $T$ and $T_{\rm std}$ reject with probabilities $0.23\%$ and $8.61\%$, respectively.

\section{Optimal Transport and Entry Games}\label{app:spaces}

The two samples in a compatibility test need not take values in the same space. In the entry game below, for instance, we observe which firms enter each market, and, for a given parameter value, we can simulate markets and record in each of them the \emph{set} of entry profiles consistent with equilibrium. We show how to test whether the model can account for the observed entry decisions without specifying how firms select among equilibria.

\subsection{Optimal Transport Duality}\label{app:characterization}

Let $P_X$ and $P_Y$ be Borel probability measures on Polish spaces $\mathcal X$ and $\mathcal Y$, let $\Q(P_X,P_Y)$ denote the set of their couplings, and let $\Gamma$ be a correspondence from $\mathcal X$ to $\mathcal Y$ with Borel graph. Assigning unit cost to every incompatible pair and zero cost to every other pair gives the transport value
\begin{equation}\label{eq:transport}
\delta(P_X,P_Y)=\inf_{Q\in\Q(P_X,P_Y)}Q\{Y\notin\Gamma(X)\}~.
\end{equation}
When the infimum is attained, it is the smallest probability with which a joint distribution with the given marginals violates the restriction. Let $C$ be a Borel set whose image $\Gamma(C)=\bigcup_{x\in C}\Gamma(x)$ is also Borel. For any $Q\in\Q(P_X,P_Y)$,
\[
P_X(C)-P_Y(\Gamma(C))\overset{(1)}{\le}Q\{X\in C,\,Y\notin\Gamma(C)\}\overset{(2)}{\le}Q\{Y\notin\Gamma(X)\}~,
\]
where (1) follows by splitting $Q\{X\in C\}$ according to whether $Y\in\Gamma(C)$ and using $Q\{X\in C,\,Y\in\Gamma(C)\}\le P_Y(\Gamma(C))$, and (2) follows from \eqref{eq:pointwise}. Taking the infimum over $Q$ gives
\begin{equation}\label{eq:dual-bound}
P_X(C)-P_Y(\Gamma(C))\le\delta(P_X,P_Y)~,
\end{equation}
so that $\delta_\C(P_X,P_Y)\le\delta(P_X,P_Y)$ for every family $\C$ as in \eqref{eq:restricted}. When the graph is closed, the infimum is attained and
\begin{equation}\label{eq:closed-duality}
\delta(P_X,P_Y)=\sup_{K\subseteq\mathcal X\text{ compact}}\big\{P_X(K)-P_Y(\Gamma(K))\big\}~,
\end{equation}
so that compatibility is equivalent to $P_X(K)\le P_Y(\Gamma(K))$ for every compact $K$. This characterization goes back to \citet[Theorem~11]{strassen:65}; see \citet{leskela:10} for the formulation with compact sets. In econometrics, \citet[Section~1.1 and Proposition~1]{ekeland/galichon/henry:10} use this duality to test incompletely specified models.

To verify \eqref{eq:closed-duality}, note that a closed graph makes the cost lower semicontinuous, so the infimum is attained \citep[Theorem~1.3]{villani:03}. Taking the open set in \citet[Theorem~1.27]{villani:03} to be the set of incompatible pairs gives \eqref{eq:closed-duality} with the supremum taken over closed sets.\footnote{If every pair is compatible, both sides are zero. For closed $C$, $\Gamma(C)$ is the projection of a closed set and hence analytic, so its probability is well defined under the completion of $P_Y$.} Compact sets suffice. For closed $C$ and $\varepsilon>0$, tightness gives a compact $K\subseteq C$ with $P_X(C\setminus K)<\varepsilon$, and since $\Gamma(K)\subseteq\Gamma(C)$,
\[
P_X(K)-P_Y(\Gamma(K))\ge P_X(C)-P_Y(\Gamma(C))-\varepsilon~.
\]
The images of compact sets are closed: if $y_j\in\Gamma(x_j)$ with $x_j\in K$ and $y_j\to y$, a subsequence of $x_j$ converges to some $x\in K$, and the closed graph gives $y\in\Gamma(x)$.

Finally, suppose that $\mathcal X=\mathcal Y$ and that $y\in\Gamma(x)$ defines a reflexive and transitive relation. For compact $K$, the set $U=\Gamma(K)$ is closed by the preceding argument, reflexivity gives $K\subseteq U\subseteq\Gamma(U)$, and transitivity gives $\Gamma(U)\subseteq U$. Replacing $K$ by the upper set $U$ therefore weakly increases the difference in \eqref{eq:closed-duality}. Conversely, every Borel upper set $U$ satisfies $\Gamma(U)=U$, so $P_X(U)-P_Y(U)$ is a lower bound on $\delta(P_X,P_Y)$. Thus the supremum over Borel upper sets equals the transport value.

\subsection{Testing Whether the Transport Value Is Zero}\label{app:transport-test}

Given independent i.i.d.\ samples from $P_X$ and $P_Y$, we wish to test $H_0:\delta(P_X,P_Y)=0$ against $H_1:\delta(P_X,P_Y)>0$. When the infimum is attained, $H_0$ is the compatibility hypothesis, but the test below also covers the case in which the infimum is zero and not attained.

Fix a family $\C$ of Borel sets with Borel images that contains the empty set, and form the array of Section~\ref{sec:transport}, with one row per observation and one column per set. In column $C$, we record
\[
\ind\{X_i\in C\}\quad\text{for observation }X_i
\qquad\text{and}\qquad
\ind\{Y_j\in\Gamma(C)\}\quad\text{for observation }Y_j~.
\]
For an assignment $a$ of the rows to groups of the original sizes $n_x$ and $n_y$, let $D_C(a)$ denote the mean of column $C$ in the $X$ group minus its mean in the $Y$ group, and let $T(a)=\sup_{C\in\C}D_C(a)$. At the original assignment $a_0$,
\[
T(a_0)=\sup_{C\in\C}\bigg\{\frac1{n_x}\sum_{i=1}^{n_x}\ind\{X_i\in C\}-\frac1{n_y}\sum_{j=1}^{n_y}\ind\{Y_j\in\Gamma(C)\}\bigg\}~,
\]
which, with a closed graph and the family of all compact sets, is the transport value for the empirical distributions.

Reassigning the rows keeps each row intact. Let $p$ denote the fraction of assignments with $T(a)\ge T(a_0)$. Alternatively, as in Algorithm~\ref{alg:pB}, draw $B$ assignments independently and uniformly, independently of the samples, and let $p_B=(1+b)/(1+B)$, where $b$ is the number of draws that satisfy this inequality.

\begin{proposition}\label{prop:zero-transport}
Suppose that $T(a)$ is a Borel measurable function of the observations for every $a$. Then, under $H_0$, for every $n_x,n_y,B\ge1$ and $\alpha\in(0,1)$,
\[
P\{p\le\alpha\}\le\alpha\qquad\text{and}\qquad P\{p_B\le\alpha\}\le\alpha~,
\]
where the second probability also averages over the simulated assignments.
\end{proposition}

\begin{proof}
\noindent\underline{Step 1:} We first generate the data from a coupling with few violations. Fix $\varepsilon>0$. Under $H_0$, there is a coupling of $P_X$ and $P_Y$ whose violation probability is below $\varepsilon$. Draw $n=n_x+n_y$ independent pairs from it and, independently, select $n_x$ pairs uniformly at random to reveal their $X$ coordinates, while the remaining pairs reveal their $Y$ coordinates. For each selection, the revealed observations come from distinct pairs, so once we place the $X$ group first they have the sampling distribution of the data. As in Appendix~\ref{app:proof-corollary}, we label each observation with its sample of origin, which determines the indicators in its row; sorting by label is measurable even when the two spaces differ. Reordering the rows and the corresponding entries of every assignment preserves all scores and hence $p$. It also preserves $p_B$ when we reorder the simulated assignments accordingly. Conditional on the selection, these remain independent and uniform. Thus both $p$-values have their original sampling distributions.

\noindent\underline{Step 2:} We now condition on the pairs. If all pairs are compatible, the row of the $X$ coordinate of each pair is weakly smaller in every column than the row of its $Y$ coordinate, by \eqref{eq:pointwise}. For any fixed reassignment, revealing the rows it selects places the smaller rows in its $X$ group and the larger rows in its $Y$ group, which minimizes every column difference simultaneously. This is the comparison in Assumption~\ref{ass:comparison}, so Lemma~\ref{lem:fixed} and Appendix~\ref{app:proof-algorithm} bound both conditional rejection probabilities by $\alpha$.

\noindent\underline{Step 3:} Finally, we let $\varepsilon$ tend to zero. By Step~2, for either test,
\[
P\{\text{reject}\}\le\alpha+P\{\text{at least one pair is incompatible}\}\le\alpha+n\varepsilon~.
\]
By Step~1, the left side depends only on the marginals and hence is the same for every $\varepsilon>0$. Letting $\varepsilon$ decrease to zero completes the proof.
\end{proof}

The following example shows why a family that recovers the transport value can yield a test with no power.

\begin{example}[Equality of distributions]\label{ex:equality}
Consider testing $P_X=P_Y$ on the real line. Here $\Gamma(x)=\{x\}$, so every set is an upper set and $\Gamma(C)=C$. We compare two families: all compact sets, and the empty set together with the half-lines $(-\infty,t]$ and $(t,\infty)$ for $t\in\R$. For the second family, the largest population violation is $\sup_t|F_X(t)-F_Y(t)|$, and the statistic is the two-sided KS statistic.

Consider the alternative
\[
\begin{aligned}
P_X&=\tfrac12\,\mathrm{Unif}[0,1]+\tfrac12\,\mathrm{Unif}[2,3]~,\\
P_Y&=\tfrac12\,\mathrm{Unif}[1,2]+\tfrac12\,\mathrm{Unif}[3,4]~.
\end{aligned}
\]
The table compares the two tests with four observations per group and full enumeration:
\[
\begin{array}{lcc}
\toprule
\text{Family} & \text{Largest population violation} & \text{Power at the 5\% level}\\
\midrule
\text{All compact sets} & 1 & 0\\
\text{Half-lines} & 1/2 & 1/8\\
\bottomrule
\end{array}
\]
For the first row, take $C=[0,1]\cup[2,3]$. Then $P_X(C)=1$ and $P_Y(C)=0$, so the transport value is one. In the sample, the pooled values are distinct with probability one, and for \emph{every} assignment the finite set of values in the $X$ group is compact and contains no value in the $Y$ group. The statistic therefore always equals one, and so does the permutation $p$-value.

For the second row, $F_X-F_Y$ rises from zero to one half, falls back to zero, and repeats. To compute power, order the eight observations. Each of the $\binom84=70$ assignments gives a path for the difference between the two empirical c.d.f.s, with four upward and four downward steps of size $1/4$. Only the two assignments that separate the groups completely attain an absolute difference of one, and their $p$-value is $2/70$. Every other assignment has a $p$-value of at least $4/70$, since it, its mirror image with the group labels interchanged, and the two separating assignments all have a statistic at least as large. The test therefore rejects precisely when the samples are completely separated.

Under this alternative, all four $X$ values lie below all four $Y$ values if and only if all the $X$ values fall in $[0,1]$ or all the $Y$ values fall in $[3,4]$, up to events of probability zero, while the reverse ordering requires all the $X$ values in $[2,3]$ and all the $Y$ values in $[1,2]$. Hence
\[
P\{\text{reject}\}
=\underbrace{2^{-4}+2^{-4}-2^{-8}}_{\text{all }X\text{ below all }Y}
+\underbrace{2^{-8}}_{\text{all }Y\text{ below all }X}
=\tfrac18~,
\]
which gives the second row of the table.
\end{example}

\subsection{Entry Games}\label{app:entry}

Consider the game in \citet[Example~4]{li/henry:26}. Two firms simultaneously decide whether to enter a market, and both observe the profit shocks $U=(U_1,U_2)$, which are independent standard normal random variables. Firm $j$ earns zero if it stays out and $U_j-\theta x_{-j}$ if it enters, where $x_{-j}$ indicates whether its competitor enters, so the parameter $\theta>0$ measures how much the presence of a competitor reduces profits.

We observe the entry profile $X$ in each of $n_x$ markets drawn independently from the same population, and we wish to test whether a given value of $\theta$ can account for the distribution of $X$, allowing any selection among pure strategy Nash equilibria. We follow the three steps of the template in Section~\ref{sec:template}.

\noindent\underline{Step 1:} We first express the null as a compatibility hypothesis. Write $10$ for the profile in which only firm 1 enters, and similarly for the other profiles, and let $G_\theta(u)$ denote the set of equilibrium profiles at $u$. When both shocks lie in $(0,\theta)$, for instance, each firm wants to enter if and only if its competitor stays out, so $G_\theta(u)=\{10,01\}$.

We take $Y=G_\theta(U)$ as the second random variable. A profile $x$ is compatible with an equilibrium set $y$ if $x\in y$, so, for any collection $C$ of profiles,
\[
\Gamma(x)=\{y:x\in y\}\qquad\text{and}\qquad\Gamma(C)=\{y:y\cap C\ne\varnothing\}~.
\]
The null holds if and only if there is a coupling of $X$ and $Y$ with $X\in Y$ almost surely \citep[Theorem~3]{galichon/henry:11}. Indeed, any equilibrium selection gives such a coupling. Conversely, given such a coupling, drawing the profile at $u$ from the conditional distribution of $X$ given $Y=G_\theta(u)$ reproduces $P_X$ and selects an equilibrium almost surely.

The null has a simple form in this game. Let $t=\Phi(\theta)$, where $\Phi$ is the standard normal c.d.f., and let $r=(t-1/2)^2$. Ignoring indifference events, which have probability zero, the equilibrium sets and their probabilities are as follows, and the last row is the only region with multiple equilibria:
\[
\begin{array}{llc}
\toprule
Y & \text{Profit shocks} & \text{Probability}\\
\midrule
\{00\} & U_1<0,\ U_2<0 & 1/4\\
\{11\} & U_1>\theta,\ U_2>\theta & (1-t)^2\\
\{10\} & U_1>0,\ U_2<\theta,\ \text{outside }(0,\theta)^2 & t/2-r\\
\{01\} & U_2>0,\ U_1<\theta,\ \text{outside }(0,\theta)^2 & t/2-r\\
\{10,01\} & (U_1,U_2)\in(0,\theta)^2 & r\\
\bottomrule
\end{array}
\]
Write $p_x=P_X(\{x\})$. The model determines the shares of markets with zero and two entrants, and the only freedom is how to divide the mass $r$ between $10$ and $01$. The null is therefore equivalent to
\[
p_{00}=1/4~,\qquad p_{11}=(1-t)^2~,\qquad t/2-r\le p_{10}\le t/2~.
\]
Every value in this interval is attainable: select $10$ with probability $(p_{10}-t/2+r)/r$ in the last row and $01$ otherwise. Since the four probabilities sum to one, this selection also gives the required $p_{01}$.

\noindent\underline{Step 2:} We now construct the statistic. Both the profile and the equilibrium set take finitely many values, so, by \eqref{eq:closed-duality}, the restrictions above are equivalent to
\[
P_X(C)\le q_\theta(C)~,\qquad q_\theta(C):=P\{G_\theta(U)\cap C\ne\varnothing\}~,
\]
for every subset $C$ of the four profiles. For instance, $C=\{10\}$ gives the upper bound on $p_{10}$, because $10$ is possible in the third and fifth rows of the table, and $C=\{00,01,11\}$ gives the lower bound, because only the third row forces $10$.

We use all 16 subsets. We choose $n_y$ in advance, simulate $n_y$ independent draws of $U$, independently of the observed markets, and compute for each draw the entire equilibrium set $Y_j$ at the candidate value of $\theta$. The statistic is
\[
T(a_0)=\max_C\bigg\{\underbrace{\frac1{n_x}\sum_{i=1}^{n_x}\ind\{X_i\in C\}}_{\text{observed share in }C}-\underbrace{\frac1{n_y}\sum_{j=1}^{n_y}\ind\{Y_j\cap C\ne\varnothing\}}_{\text{simulated share admitting a profile in }C}\bigg\}~,
\]
which is the empirical transport value. To see how the statistic handles multiple equilibria, consider three columns of the indicator array:
\[
\begin{array}{lccc}
\toprule
 & \{10\} & \{01\} & \{10,01\}\\
\midrule
\text{Observed market with }X=10 & 1 & 0 & 1\\
\text{Simulated market with }Y=\{10,01\} & 1 & 1 & 1\\
\bottomrule
\end{array}
\]
The simulated market admits either single entrant and counts once in the union, so we never have to decide which firm enters in that market.

\noindent\underline{Step 3:} We now compute the permutation $p$-value. We pool the rows and reassign them to groups of the original sizes $n_x$ and $n_y$; if the simulated market in the display moves to the $X$ group, for instance, its three entries remain $(1,1,1)$. For each assignment, we take the largest difference in column means, and we use either all assignments or Algorithm~\ref{alg:pB}, as in Appendix~\ref{app:transport-test}.

Let $p_\theta$ denote the resulting $p$-value, and reject the candidate value if $p_\theta\le\alpha$. Inverting these tests gives the confidence set
\[
\widehat\Theta_{1-\alpha}=\{\theta>0:p_\theta>\alpha\}~,
\]
which, by Proposition~\ref{prop:zero-transport}, contains any given compatible value with probability at least $1-\alpha$. This probability averages over the observed markets, the simulated shocks, and any random reassignments, and the same shocks can be reused across candidate values.

The number of simulated markets $n_y$ determines how precisely we estimate $q_\theta(C)$, while the number of reassignments $B$ in Algorithm~\ref{alg:pB} determines how closely we approximate the permutation distribution for the resulting array; increasing $B$ leaves the array unchanged.

\subsection{Why Simulate a Second Sample?}\label{app:known-shocks}

In this game we can compute $q_\theta(C)$ directly from the table above, so simulating a second sample introduces additional sampling variation. The appeal of doing so is that we can apply exactly the same procedure as in the main text, even in games where finding the equilibria for each draw of the shocks is straightforward but computing the probabilities of the corresponding regions is difficult.

It is instructive to compare our procedure with that of \citet{li/henry:26}, who provide finite-sample inference in incomplete models. Their general procedure also simulates the latent variables. For discrete outcomes, their Section~3.2 shows how to use the probabilities of the different equilibrium sets directly. To illustrate the comparison, consider an analogue of this procedure using our binary cost.

For a list of entry profiles $x=(x_1,\ldots,x_{n_x})$, let
\[
S_\theta(x)=\max_C\bigg\{\frac1{n_x}\sum_{i=1}^{n_x}\ind\{x_i\in C\}-q_\theta(C)\bigg\}~.
\]
The test statistic is $S_\theta(x)$ evaluated at the observed profiles. To obtain a reference distribution, simulate $n_x$ equilibrium sets $y_1,\ldots,y_{n_x}$ and compute the largest value of the statistic over all possible equilibrium selections. With our binary cost, this amounts to computing
\[
\max_{x_i\in y_i,\,i=1,\ldots,n_x}S_\theta(x)=\max_C\bigg\{\frac1{n_x}\sum_{i=1}^{n_x}\ind\{y_i\cap C\ne\varnothing\}-q_\theta(C)\bigg\}~,
\]
where the equality follows by interchanging the two maxima and noting that, for a given $C$, we can select a profile in $C$ whenever $y_i$ contains one.

Under the null, the observed profiles constitute one possible selection from the equilibrium sets of the actual markets. The maximum over all selections therefore provides an upper bound on the observed statistic, and repeated simulation of the profit shocks allows us to approximate the distribution of this upper bound. As long as the shocks are independent across markets, this argument accommodates dependence in equilibrium selection across markets, whereas our procedure requires i.i.d.\ markets.

Interestingly, the two approaches use the same indicators for the simulated markets, but use them for different purposes. In the calculation above, the known probabilities enter the test statistic and simulation provides the reference distribution. In our approach, simulation provides estimates of the probabilities that enter the test statistic and permutation provides the reference distribution.

\section{Power Bounds}\label{supp:power}

This section collects the derivations behind Section~\ref{sec:power}: the cutoffs $c_\alpha$ in Table~\ref{tab:power}, and the sharper lower bound in Lemma~\ref{lem:power} with its numerical evaluation.

\subsection{Cutoffs}\label{supp:cutoffs}

This subsection describes the cutoffs $c_\alpha$ in Table~\ref{tab:power} and shows that they tend to zero. Fix a pooled sample $w$, and let $A$ be uniformly distributed on $\A$. For an ordering of the $n$ positions that does not depend on $A$, let
\[
S_0=0\qquad\text{and}\qquad S_j=\sum_{i=1}^j\Big(\frac{1-A_{(i)}}{n_x}-\frac{A_{(i)}}{n_y}\Big)~,\qquad j=1,\dots,n~,
\]
where $A_{(i)}$ is the entry of $A$ at the $i$th position in the ordering, so that $S_n=0$. Since $A$ is uniform on $\A$, the distribution of $(S_0,\dots,S_n)$ is the same for every ordering. For dominance and instrument validity, a single ordering bounds the statistic at every assignment by a function of this path, and we take $c_\alpha$ to be the smallest $c\ge0$ such that this function exceeds $c$ with probability at most $\alpha$. For Jobs First, we order the observations separately for each upper set and combine the resulting tail probabilities by a union bound. In each case, the fraction of assignments $a$ with $T(a,v(w))>c_\alpha$ is at most $\alpha$, as Section~\ref{sec:power} requires.

In Example~\ref{ex:sd}, the family consists of the half-lines $C_t=(t,\infty)$ and the empty set. Order the pooled observations from largest to smallest. For every $t$, the observations in $C_t$ occupy the first $k$ positions for some $k$, so $D_{C_t}$ equals $S_k$; ties only restrict which $k$ can occur. The statistic is therefore at most $\max_jS_j$, and we use the smallest $c\ge0$ with $P\{\max_jS_j>c\}\le\alpha$.

For instrument validity, order the untreated observations by outcome, followed by the treated observations by outcome. For an interval $J$, the treated observations with outcomes in $J$ occupy consecutive positions $k+1,\dots,l$, so the difference for $B_1(J)$ in \eqref{eq:iv-stat} equals $S_l-S_k$. The untreated observations with outcomes in $J$ also occupy consecutive positions $k'+1,\dots,l'$, and since $S_n=0$ the difference for $B_0(J)^c$ equals $S_{k'}-S_{l'}$. Both differences are at most $\max_jS_j-\min_jS_j$, and we use the smallest $c\ge0$ with $P\{\max_jS_j-\min_jS_j>c\}\le\alpha$.

For Jobs First, the family consists of the empty set and 16 upper sets, each with $\Gamma(C)=C$. If $k$ pooled observations lie in a given set, ordering them first shows that its difference has the distribution of $S_k$. Equivalently, $S_k=J_k/n_x-(k-J_k)/n_y$, where $J_k$, the number of these observations assigned to the $X$ group, is hypergeometric with $n_x$ draws from $n$ observations of which $k$ lie in the set. A union bound over the 16 sets, which requires no independence across sets, shows that it suffices to use the smallest $c\ge0$ with
\[
16\max_{0\le k\le n}P\{S_k>c\}\le\alpha~.
\]

The path probabilities for the first two tests can be computed exactly by counting paths. Each assignment corresponds to a path with $n_x$ steps of size $1/n_x$ and $n_y$ steps of size $-1/n_y$, and all paths are equally likely. The number of paths that reach a given point after $j$ steps is the sum of the numbers that reach its two possible predecessors, and tracking the running maximum, or the running maximum and minimum, gives the distribution of $\max_jS_j$ or of the range. In Table~\ref{tab:power}, $n_x=n_y$, so $n_xS_j$ is an integer and the three cutoffs are multiples of $1/n_x$. We write $h=1+n_xc_\alpha$, so that a statistic exceeds $c_\alpha$ exactly when it is at least $h/n_x$.

Finally, all three cutoffs tend to zero as $n_x,n_y\to\infty$ for fixed $\alpha\in(0,1)$. To see this, draw two independent i.i.d.\ samples of sizes $n_x$ and $n_y$ from the uniform distribution on $(0,1)$. Order the pooled draws from smallest to largest and record their group labels. Every label sequence with these group sizes is equally likely. If $G_x$ and $G_y$ are the empirical c.d.f.s of these auxiliary samples, their difference visits exactly the successive values of the path, since the draws are distinct almost surely. Hence
\[
 \max_{0\le j\le n}|S_j|
 \ \overset{d}{=}\ \sup_{0\le t\le1}|G_x(t)-G_y(t)|
 \ \le\ \sup_{0\le t\le1}|G_x(t)-t|+\sup_{0\le t\le1}|G_y(t)-t|~.
\]
Both terms tend to zero in probability by the Glivenko--Cantelli theorem. The maximum and the range of the path are bounded by twice its largest absolute value. For Jobs First,
\[
 16\max_k P\{S_k>c\}\le16P\{\max_j|S_j|>c\}~.
\]
Thus every fixed $c>0$ eventually satisfies all three cutoff requirements, which proves the claim.

\subsection{A Sharper Lower Bound}\label{supp:binomial}

For a fixed set $C$, the difference $D_C(a_0,v(W))$ depends on the data only through two independent binomial counts. For independent $U\sim\mathrm{Bin}(n_x,b)$ and $V\sim\mathrm{Bin}(n_y,q)$, let
\[
\varpi_\alpha(b,q)=P\{U/n_x-V/n_y>c_\alpha\}~,
\]
where $c_\alpha$ is any cutoff with the property in Section~\ref{sec:power}. The function $\varpi_\alpha$ is continuous, since it is a finite sum of products of binomial probabilities, nondecreasing in $b$, and nonincreasing in $q$.

\begin{lemma}\label{lem:power}
In the setting of Corollary~\ref{cor:rows}, fix $d\in[0,1]$. Then, for every $P\in\mathbf P$ with $\delta_\C(P_X,P_Y)\ge d$,
\begin{equation}\label{eq:power-binomial}
P\{p(a_0,v(W))\le\alpha\}\ge\min_{0\le q\le1-d}\varpi_\alpha(q+d,q)~.
\end{equation}
The right side exceeds $\alpha$ whenever $d$ satisfies \eqref{eq:power-threshold}.
\end{lemma}

\begin{proof}
\noindent\underline{Step 1:} We first bound power using a single set. Fix $C\in\C$, and let $b_C=P_X(C)$ and $q_C=P_Y(\Gamma(C))$. The number of observations in the $X$ sample that lie in $C$ and the number in the $Y$ sample that lie in $\Gamma(C)$ are independent, with distributions $\mathrm{Bin}(n_x,b_C)$ and $\mathrm{Bin}(n_y,q_C)$, and $D_C(a_0,v(W))$ is the difference of the corresponding fractions. As in Section~\ref{sec:power}, the test rejects when this difference exceeds $c_\alpha$, so
\[
P\{p(a_0,v(W))\le\alpha\}\ge\varpi_\alpha(b_C,q_C)~.
\]

\noindent\underline{Step 2:} We now pass to the supremum. The largest violation need not occur at any one set, but we can take limits of the two probabilities along a sequence of sets. Let $\Delta=\delta_\C(P_X,P_Y)$ and choose sets $C_k\in\C$ with $b_{C_k}-q_{C_k}\to\Delta$. The pairs $(b_{C_k},q_{C_k})$ lie in $[0,1]^2$, so along a subsequence they converge to some $(b,q)$ with $b-q=\Delta\ge d$, and then $0\le q\le b-d\le1-d$. Hence
\[
P\{p(a_0,v(W))\le\alpha\}\overset{(1)}{\ge}\varpi_\alpha(b,q)\overset{(2)}{\ge}\varpi_\alpha(q+d,q)\overset{(3)}{\ge}\min_{0\le u\le1-d}\varpi_\alpha(u+d,u)~,
\]
where (1) follows from Step~1 applied to $C_k$ along the subsequence and the continuity of $\varpi_\alpha$, (2) holds because $\varpi_\alpha$ is nondecreasing in its first argument and $b\ge q+d$, and the minimum in (3) exists because $\varpi_\alpha(u+d,u)$ is continuous in $u$ on the compact interval $[0,1-d]$.

\noindent\underline{Step 3:} Finally, we compare the bound with \eqref{eq:power}. Suppose that $d>c_\alpha$. For every $q\in[0,1-d]$, the difference $U/n_x-V/n_y$ with $U\sim\mathrm{Bin}(n_x,q+d)$ and $V\sim\mathrm{Bin}(n_y,q)$ has mean $d$, and Hoeffding's inequality, applied as in Section~\ref{sec:power}, gives
\[
\varpi_\alpha(q+d,q)\ge1-\exp\{-2m(d-c_\alpha)^2\}~.
\]
Given $d>c_\alpha$, the right side exceeds $\alpha$ if and only if \eqref{eq:power-threshold} holds.
\end{proof}

Step~3 also shows that the right side of \eqref{eq:power-binomial} at $d=\Delta$ is at least the bound in \eqref{eq:power}. The condition in \eqref{eq:power-threshold} is only sufficient, and the minimum can exceed $\alpha$ even when $d\le c_\alpha$. For instance, for instrument validity with 250 observations per group, $d=0.15$ is below $c_{.05}=0.152$, yet the calculation below bounds the minimum from below by $0.405$.

The entries in parentheses in Table~\ref{tab:power} are computed as follows. Evaluating $\varpi_\alpha(q+d,q)$ only at grid points could overstate the minimum. Instead, we partition $[0,1-d]$ into intervals of length $0.001$. For $q$ in an interval $[l,r]$, we have $q+d\ge l+d$ and $q\le r$, so the monotonicity of $\varpi_\alpha$ gives $\varpi_\alpha(q+d,q)\ge\varpi_\alpha(l+d,r)$ throughout the interval. With $h$ as in Appendix~\ref{supp:cutoffs}, the event in $\varpi_\alpha$ is $U-V\ge h$, and we compute $\varpi_\alpha(l+d,r)$ by conditioning on $V$ and summing the binomial tail probabilities of $U$. We report the smallest of these values over the intervals, rounded down, which is a conservative lower bound on the minimum in \eqref{eq:power-binomial}.

\section{Additional Results for Jobs First}\label{sec:app-mixed}

In Section~\ref{sec:application}, we follow KT in discarding mixed quarters and assume that a woman's last quarter would be mixed under both policies or under neither. In this appendix, we explore what can be learned without this assumption. We retain every woman, so that the two samples are the two experimental groups. The last quarter may now also be mixed with zero earnings ($M_0$), with positive earnings at or below the cutoff ($M_1$), or with earnings above it ($M_2$). Let $M=\{M_0,M_1,M_2\}$, and let $P_X$ and $P_Y$ refer to the nine states of the last quarter. We keep KT's restrictions only when the quarter is unmixed under both policies and allow every move that involves a mixed quarter, so that $Y\in\Gamma^*(X)$, where
\[
\Gamma^*(x)=\Gamma(x)\cup M\ \text{ for }x\in\mathcal S\qquad\text{and}\qquad\Gamma^*(x)=\mathcal S\cup M\ \text{ for }x\in M~,
\]
with $\Gamma$ as in \eqref{eq:jf-gamma}.

The correspondence $\Gamma^*$ is not an order, and the two samples need different indicators. Since the state space is finite, $P_X$ and $P_Y$ are compatible if and only if $P_X(C)\le P_Y(\Gamma^*(C))$ for every set $C$ (Appendix~\ref{app:characterization}). A set that contains a mixed state has the whole space as its image and imposes no restriction. A nonempty set of unmixed states can be replaced by the smallest upper set of \eqref{eq:jf-gamma} that contains it without changing its image under $\Gamma^*$. The restrictions are therefore
\[
P_X(U)\le P_Y(U\cup M)~,\qquad U=\{1p\}\cup H~,\quad H\subseteq\{0n,1n,2n,2p\}~.
\]
Following Section~\ref{sec:transport}, an AFDC observation records whether its state lies in $U$, a Jobs First observation records whether its state lies in $U\cup M$, and we permute these rows intact, as Corollary~\ref{cor:rows} allows.

\end{document}